\documentclass[oneside]{article}

\usepackage[utf8]{inputenc}
\usepackage[a4paper, margin=4cm]{geometry}
\usepackage{parskip}
\usepackage{comment}
\usepackage{amssymb}
\usepackage{bbm}
\usepackage{enumerate}
\usepackage[english]{babel}
\usepackage{tipa}
\usepackage{amsmath}
\usepackage{wasysym}
\usepackage{makecell}
\usepackage{listings}
\usepackage{url}
\usepackage{mathtools}
\usepackage{amsthm}
\usepackage[colorlinks=true,
            linkcolor=blue,
            citecolor=blue,
            urlcolor=blue]{hyperref}
\usepackage{cleveref}
\usepackage{multirow}
\usepackage{subfig,graphicx}
\usepackage[toc,page,title]{appendix}
\PassOptionsToPackage{table}{xcolor}
\usepackage{colortbl}
\usepackage{booktabs}
\usepackage[table]{xcolor}
\usepackage{array}
\usepackage{caption}
\usepackage[export]{adjustbox}
\usepackage[numbers,sort&compress]{natbib}
\usepackage{float}
\floatstyle{plaintop}
\restylefloat{table}

\numberwithin{equation}{section}
\newtheorem{theorem}{Theorem}[section] 
\newtheorem{lemma}[theorem]{Lemma} 
\newtheorem{proposition}[theorem]{Proposition} 
\newtheorem{corollary}[theorem]{Corollary} 
\newtheorem{exmp}{Example}[section]

\begin{document}

\title{Pattern formation driven by non-local intra- and interspecific competition in two-population systems
\author{
Jelle van der Voort\thanks{Mathematical Institute, Leiden University, 2300 RA, Leiden, Netherlands} 
\quad 
Arjen Doelman$^*$
}
}

\maketitle

\begin{abstract}
\noindent In this work, we extend the general one-component modelling framework introduced in \citep{vanderVoort2026}, in which non-local interactions are purely competitive and functional forms are largely unspecified, to a system of two competing populations. We consider both local and non-local competitive interactions and investigate three settings that differ in the combination of non-local intra- and interspecific interactions included. For each setting, we derive conditions under which Turing and Turing-Hopf instabilities can occur or are excluded. We find that the pattern-forming mechanisms identified in the one-component framework can also operate in the two-component setting. Nonetheless, Turing instabilities may also occur in the absence of these mechanisms, revealing an additional pathway to pattern formation that requires both populations to also compete locally with one another. Furthermore, the interplay between non-local intra- and interspecific interactions can induce Turing-Hopf instabilities that drive spatio-temporal dynamics, including travelling patterns. These results provide a basis for the systematic analysis of pattern-forming instabilities and the ecological mechanisms underlying them in a general two-component framework that incorporates all non-local intra- and interspecific competitive interactions simultaneously.
\end{abstract}

\vspace*{\fill}

Author for correspondence: Jelle van der Voort\\
Email: \textit{j.van.der.voort@math.leidenuniv.nl} 

\section{Introduction}

In recent work \citep{vanderVoort2026}, we introduced a general one-component framework for population dynamics in which all non-local interactions are purely competitive. Unlike other models of non-local competition \citep{Britton1989,Fuentes2003,Clerc2005,MartinezGarcia2013a,MartinezGarcia2013b}, this modelling framework leaves the model functions and the symmetric kernel function governing the non-local interactions largely unspecified, subject only to minimal conditions required for ecological consistency. This generality allows the framework to encompass a broad range of models, including those studied in \citep{Britton1989,Fuentes2003,Clerc2005}, as well as more complex configurations with highly non-linear terms. For this general framework, we systematically analyzed the occurrence of pattern-forming instabilities and identified two mechanisms that can generate Turing instabilities. The first mechanism, which is well-documented in the literature \citep{Pigolotti2007,Pigolotti2010,MartinezGarcia2013a,MartinezGarcia2013b}, involves the formation of competitive pressure zones, i.e., regions between areas with a high population density that experience elevated competitive pressure from their surroundings. The second mechanism, which had not previously been identified, operates when local population growth outpaces the susceptibility to non-local competition as the population density increases. Through specific examples, we showed that both mechanisms can drive the formation of stable spatial patterns.

Since ecosystems rarely consist of a single species, a natural extension of this one-component framework follows by introducing a second population that interacts with the first. Competitive interactions in such a setting can be either local or non-local, and either intraspecific (acting within the population exerting the interaction) or interspecific (acting on the other population). A systematic analysis of the mechanisms underlying pattern-forming instabilities in a general two-component framework that incorporates all combinations of local and non-local, intra- and interspecific competitive interactions has not yet been performed.

Previous studies have investigated both pattern formation and pattern dynamics in two-component systems with non-local interactions, but only for specific models with prescribed functional forms. In particular, the non-local diffusive Lotka-Volterra competition model and its variations have been extensively studied in this context \citep{Segal2013,Ni2018,Andreguetto2021,Simoy2023}. Other studies have considered different settings, including models with aggregation \citep{Britton1989} and the Allee effect \citep{Tanzy2015}. In some of these studies, Turing instabilities leading to spatial pattern formation are associated with the formation of competitive pressure zones \citep{Segal2013,Andreguetto2021,Simoy2023}. In other studies, local population growth outpaces the susceptibility to non-local competition \citep{Britton1989,Tanzy2015}. However, in \citep{Ni2018}, neither of the two mechanisms identified for the one-component framework is active, yet Turing instabilities still occur. The same holds for the model studied in \citep{Andreguetto2021} when the authors' top-hat kernel is replaced by a kernel function with a non-negative Fourier transform. This demonstrates that the introduction of a second population can give rise to additional pathways to Turing instabilities beyond those identified in the one-component framework.

In addition to Turing instabilities, dynamical systems may also exhibit Turing-Hopf instabilities\footnote{Sometimes referred to as wave instabilities \citep{Villar-Sepúlveda2023}, to avoid confusion with the codimension-two bifurcation associated with the simultaneous occurrence of a Turing and a Hopf bifurcation.}. This related type of instability, which we discuss in detail in Section \ref{section: Turing-type instabilities}, typically gives rise to spatio-temporal dynamics, including travelling and oscillating patterns \citep{Villar-Sepúlveda2023}. Moving patterns arising from Turing-Hopf instabilities are well-studied on sloped terrains, which are modelled by including advection in local models \citep{Siero2015,Bastiaansen2019} and by using asymmetric kernel functions in non-local models \citep{Tanzy2013,Bayliss2015}. In $N$-component reaction-diffusion systems, such instabilities can only occur when $N \geq 3$ \citep{Korvasová2015,Villar-Sepúlveda2023}. For the two-component non-local model studied in \citep{Segal2013}, it was explicitly shown that Turing-Hopf instabilities cannot occur. By contrast, \citep{Simoy2023} reported time-periodic travelling patterns in a relatively similar model, which we hypothesize to originate from a Turing-Hopf instability. How non-local competitive interactions can drive Turing-Hopf instabilities in two-component models with symmetric kernel functions that represent a flat terrain has not yet been studied.

In this study, we aim to address these gaps in the literature. In particular, we investigate the conditions under which Turing and Turing-Hopf instabilities can occur in two-component systems where both local and non-local interactions between the different populations are purely competitive. We are particularly interested in scenarios where the mechanisms identified for the one-component framework, namely competitive pressure zones and growth-outpacing-susceptibility, are absent. A comprehensive instability analysis of a general two-component framework with unspecified functional forms and all combinations of local and non-local, intra- and interspecific interactions is a complicated task. Here, we take a first step towards this goal by considering three ecologically meaningful subsettings that differ in the non-local interactions included. For these subsettings, we identify and interpret conditions under which Turing and Turing-Hopf instabilities can occur or are excluded. 

The body of this paper is structured as follows. In Section \ref{section: recap}, we briefly recap the analysis and results of \citep{vanderVoort2026} for the one-component non-local framework to provide a basis for comparison. In Section \ref{section: pattern-forming instabilities in two component systems}, we introduce the concepts of Turing and Turing-Hopf instabilities in spatially extended systems with two components. In Section \ref{section: a general non-local framework}, we formulate a general framework for two competing populations with local and non-local, and intra- and interspecific interactions. We then establish conditions under which Turing and Turing-Hopf instabilities can or cannot occur in three distinct subsettings in Sections \ref{section: separate root zones}, \ref{section: overlapping root zones} and \ref{section: only non-local interspecific}. Finally, we discuss our results and outline directions for future research.

\section[Turing instabilities in the non-local one-component framework]{Turing instabilities in the non-local\texorpdfstring{\\}{ } one-component framework}
\label{section: recap}

In this section, we briefly review the analysis and results of \citep{vanderVoort2026} in the context of population dynamics. The one-component non-local framework considered reads,
\begin{align}
\label{model: general one component}
    \frac{\partial u}{\partial t} &= g(u) - s(u) \int \phi\left(x'-x\right)\, c(u(x',t))\, dx' + D \Delta u.
\end{align}
The variable $u(x,t)$ denotes the population density at location $x$ and time $t$. The function $g(u)$ represents the local, non-spatial dynamics, including both population growth and mortality. The function $s(u) \geq 0$ represents the population's susceptibility to non-local competition, while $c(u) \geq 0$ represents the competitive impact of the non-local interaction exerted by the population. We impose the condition $c'(u) > 0$, so that the competitive pressure increases with the population density. Furthermore, $s(u)$ and $c(u)$ are assumed to vanish only at $u=0$, ensuring that non-local competition occurs as soon as the population is present. The spatial extent and shape of the non-local interactions are governed by the kernel function $\phi(x)$, which is assumed to be positive, symmetric, non-increasing in $|x|$, and normalized. Finally, population spread is modelled by diffusion with diffusion coefficient $D>0$.

The homogeneous equilibria of model (\ref{model: general one component}) follow by solving,
\begin{align}
\label{equation: homogeneous equilibria one-component}
    g(u)=s(u)c(u).
\end{align}
We assume that this equation admits a positive homogeneous equilibrium $\bar{u}$. The dispersion relation associated with this equilibrium equals,
\begin{align}
\label{equation: dispersion relation}
    \omega(k;\bar{u}) =  s(\bar{u})\left(\left.\frac{d}{du}\left(\frac{g(u)}{s(u)}\right)\right\rvert_{u=\bar{u}}-c'(\bar{u})\hat{\phi}(k)\right) - Dk^2.
\end{align}
The equilibrium $\bar{u}$ is Turing unstable if $\omega(0;\bar{u})<0$ (which we assume to hold), but $\omega(k;\bar{u})>0$ over a non-zero range of wavenumbers $k$. This occurs when $D < D_\text{max}$, where,
\begin{align}
\label{equation: Dmax}
    D_\text{max} \coloneqq s(\bar{u})\max_{k>0} \left( \frac{\left.\frac{d}{du}\left(\frac{g(u)}{s(u)}\right)\right\rvert_{u=\bar{u}}-c'(\bar{u})\hat{\phi}(k)}{k^2}\right).
\end{align}
For $D_\text{max}$ to be positive, we require
\begin{align}
\label{condition: necessary}
     \left.\frac{d}{du}\left(\frac{g(u)}{s(u)}\right)\right\rvert_{u=\bar{u}}-c'(\bar{u}) \min_{k}\hat{\phi}(k) > 0.
\end{align}
In summary, for $\bar{u}$ to be Turing unstable, either
\begin{align}
\label{condition: negative Fourier transform}
\min_{k}\hat{\phi}(k)<0,
\end{align}
or
\begin{align}
\label{condition: growth outpacing susceptibility}
\left.\frac{d}{du}\left(\frac{g(u)}{s(u)}\right)\right\rvert_{u=\bar{u}}>0,
\end{align}
must be satisfied.

Condition (\ref{condition: negative Fourier transform}) requires the Fourier transform of the kernel function $\phi(x)$ to take negative values. This allows the competitive pressure to become elevated in the regions between areas with a high population density, due to the cumulative competitive impact of the surrounding populations. The emergence of such competitive pressure zones leads to spatial patterns \citep{Pigolotti2007,Pigolotti2010,MartinezGarcia2013a,MartinezGarcia2013b}.

Condition (\ref{condition: growth outpacing susceptibility}) states that, near the equilibrium $\bar{u}$, the ratio of local population growth to competitive susceptibility increases with the population density. Consequently, a local increase in population density arising from a heterogeneous perturbation can continue to grow while suppressing population growth in its surroundings through non-local competition. This positive feedback loop can drive pattern formation.

When neither condition (\ref{condition: negative Fourier transform}) nor condition (\ref{condition: growth outpacing susceptibility}) holds, model (\ref{model: general one component}) does not exhibit Turing instabilities.

\section{Turing-type instabilities in two-component systems}
\label{section: pattern-forming instabilities in two component systems}

In this section, we derive the conditions under which a homogeneous equilibrium loses its stability through a Turing or a Turing-Hopf bifurcation in a general spatially extended modelling framework for two interacting components. These results provide the basis for the analysis in the upcoming sections, where we consider specific configurations of this framework that include non-local competitive interactions.

\subsection{The modelling framework}

We consider a class of spatially explicit dynamical systems that consist of two interacting components:
\begin{align}
\begin{split}
\label{model: very general two components}
    \dot u &= g^p(u,v) + \mathcal{S}^p[u,v],\\
    \dot v &= g^q(u,v) + \mathcal{S}^q[u,v].
\end{split}
\end{align}
Here, $u = u(x,t)$ and $v = v(x,t)$, where $x \in \mathbb{R}$ is the spatial coordinate and $t \in \mathbb{R}_{\geq 0}$ is the time. For each component $n\in\{p,q\}$, the function $g^n$ represents the local, non-spatial dynamics, while the operator $\mathcal{S}^n$ accounts for spatially explicit processes. The latter may include local transport mechanisms, such as diffusion and advection, as well as non-local interactions that link spatially separated locations. Due to the generality of its formulation, framework (\ref{model: very general two components}) encompasses a broad range of spatially explicit models. For instance, if both spatial operators are Laplacians, the framework reduces to a general two-component reaction-diffusion system. Alternatively, one or both operators may include integral terms, which shows that integro-differential equations are also included in the framework.

\subsection{Linear stability analysis}
\label{subsection: linear stability analysis very general}

Homogeneous equilibria of system (\ref{model: very general two components}) satisfy
\begin{align}
\label{equation: hsse very general}
\begin{split}
    g^p(u,v) &= - \mathcal{S}^p[u,v],\\
    g^q(u,v) &= - \mathcal{S}^q[u,v].
\end{split}
\end{align}
We consider an arbitrary homogeneous equilibrium $(\bar{u},\bar{v})$ that solves the system of equations (\ref{equation: hsse very general}). Its stability properties can be determined by tracking the evolution of small perturbations around $(\bar{u},\bar{v})$. To this end, we introduce the Fourier ansatz,
\begin{align}
\label{equation: Fourier ansatz}
\begin{pmatrix} u(x,t) \\ v(x,t) \end{pmatrix} = \begin{pmatrix} \bar{u} \\ \bar{v} \end{pmatrix} + \varepsilon e^{\omega t +ikx} \begin{pmatrix} \tilde{u} \\ \tilde{v} \end{pmatrix} +\text{c.c}. ,
\end{align}
where the constant $\varepsilon>0$ is assumed to be sufficiently small, $(\tilde{u},\tilde{v})^\top$ is a constant vector and $\text{c.c.}$ denotes the complex conjugate. Furthermore, $\omega$ represents the growth rate of the perturbation, while $k$ is its wavenumber.

Substituting this ansatz into (\ref{model: very general two components}) and linearizing around $(\bar{u},\bar{v})$ yields the $\mathcal{O}(\varepsilon)$ eigenvalue problem
\begin{align}
\label{equation: standard two component eigenvalue}
    \omega \begin{pmatrix} \tilde{u} \\ \tilde{v}\end{pmatrix} = \mathcal{A}(k;(\bar{u},\bar{v})) \begin{pmatrix} \tilde{u} \\ \tilde{v}\end{pmatrix},
\end{align}
where $\mathcal{A}(k;(\bar{u},\bar{v}))$ is the $2 \times 2$ stability matrix. The dependence of this matrix on the wavenumber $k$ originates from the spatially explicit operators $\mathcal{S}^p$ and $\mathcal{S}^q$. Solving the eigenvalue problem (\ref{equation: standard two component eigenvalue}) gives the two eigenvalues
\begin{align}
\label{equation: eigenvalues}
    \omega_\pm(k;(\bar{u},\bar{v})) &= \frac{\operatorname{Tr}\left(\mathcal{A}(k;(\bar{u},\bar{v}))\right)\pm \sqrt{\left(\operatorname{Tr}\left(\mathcal{A}(k;(\bar{u},\bar{v}))\right)\right)^2-4 \,\operatorname{Det}\left(\mathcal{A}(k;(\bar{u},\bar{v}))\right)}}{2}.
\end{align}
The homogeneous equilibrium $(\bar{u},\bar{v})$ is stable against perturbations with wavenumber $k$ if $\text{Re}\left(\omega_\pm(k;(\bar{u},\bar{v}))\right)<0$.

From this point onwards, we assume that the matrix $\mathcal{A}(k;(\bar{u},\bar{v}))$ is real-valued for all $k$, since this is the case for all non-local models considered in the subsequent sections\footnote{This follows from the symmetry of the spatial operators under the transformation $x \rightarrow -x$}. Under this assumption, both eigenvalues in (\ref{equation: eigenvalues}) have negative real parts if and only if,
\begin{align}
\label{condition: stability I}
    \operatorname{Det}\left(\mathcal{A}(k;(\bar{u},\bar{v}))\right) &> 0,\\
\label{condition: stability II}
    \operatorname{Tr}\left(\mathcal{A}(k;(\bar{u},\bar{v}))\right) &< 0.
\end{align}
These well-known stability criteria follow directly from the expressions for the eigenvalues in (\ref{equation: eigenvalues}) (see Appendix \ref{appendix: Turing and Turing-Hopf}). In particular, if the conditions (\ref{condition: stability I})-(\ref{condition: stability II}) hold for all $k$, then $(\bar{u},\bar{v})$ is stable against both spatially homogeneous and heterogeneous perturbations. 

\subsection{Turing-type instabilities}
\label{section: Turing-type instabilities}

Stable, spatially heterogeneous structures in the general system (\ref{model: very general two components}) can be generated by a variety of mechanisms, such as wave-pinning \citep{Champneys2021} and phase separation \citep{Liu2013}. In this work, however, we focus on patterns emerging from Turing-type instabilities, since non-local interactions have been shown to drive these symmetry-breaking instabilities \citep{Britton1989,Segal2013,MartinezGarcia2013b}. A Turing-type instability is present in the system (\ref{model: very general two components}) when a homogeneous equilibrium $(\bar{u},\bar{v})$ is I) stable against homogeneous perturbations ($k=0$), II) stable against heterogeneous perturbations with arbitrarily short wavelengths ($k \rightarrow \pm\infty$), and III) unstable against a set of heterogeneous perturbations with wavenumbers in a finite interval ($k \in [k_-,k_+]$ with $0 \notin [k_-,k_+]$). In other words, in this study we consider the formation of patterns when the equilibrium $(\bar{u},\bar{v})$ is temporally stable, yet spatially unstable, while the problem is not ill-posed.

Temporal stability is met precisely when,
\begin{align}
\label{condition: temporal stability determinant}
    \operatorname{Det}\left(\mathcal{A}(0;(\bar{u},\bar{v}))\right) &> 0,\\
\label{condition: temporal stability trace}
    \operatorname{Tr}\left(\mathcal{A}(0;(\bar{u},\bar{v}))\right) &< 0,
\end{align}
while well-posedness requires,
\begin{align}
\label{condition: high-frequency stability determinant}
    \lim_{k\rightarrow \pm \infty}\operatorname{Det}\left(\mathcal{A}(k;(\bar{u},\bar{v}))\right) &\geq 0,\\
\label{condition: high-frequency stability trace}
    \lim_{k\rightarrow \pm \infty}\operatorname{Tr}\left(\mathcal{A}(k;(\bar{u},\bar{v}))\right) &\leq 0.
\end{align}
These four conditions follow directly from the stability criteria (\ref{condition: stability I})-(\ref{condition: stability II}) evaluated at $k=0$ and in the limit $k \rightarrow \pm \infty$. Whether these conditions can be fulfilled depends strongly on the specific choices of the non-spatial functions $g^p$ and $g^q$, and the spatial operators $\mathcal{S}^p$ and $\mathcal{S}^q$. Consequently, these conditions must be evaluated explicitly for specific model configurations or subclasses of the general framework.

Given that these conditions are satisfied, the remaining question is whether the homogeneous equilibrium $(\bar{u},\bar{v})$ can become spatially unstable. This occurs when, under a varying bifurcation parameter, the determinant $\operatorname{Det}\left(\mathcal{A}(k;(\bar{u},\bar{v}))\right)$ becomes negative, or the trace $\operatorname{Tr}\left(\mathcal{A}(k;(\bar{u},\bar{v}))\right)$ becomes positive over some finite interval of non-zero wavenumbers $k$.

First, we consider the case where, under a varying bifurcation parameter,
\begin{align}
\label{condition: Turing bifurcation}
\min_k \operatorname{Det}\left(\mathcal{A}(k;(\bar{u},\bar{v}))\right) = 0 \quad \text{while} \quad
\max_k \operatorname{Tr}\left(\mathcal{A}(k;(\bar{u},\bar{v}))\right) < 0.
\end{align}
This scenario corresponds to a single real eigenvalue crossing the imaginary axis while the other eigenvalue remains negative, i.e., a standard Turing bifurcation (see Appendix \ref{appendix: Turing and Turing-Hopf}). This type of bifurcation is typically associated with the formation of stationary spatial patterns. Depending on the specific non-linear dynamics, however, it may also generate a patterned transient that forms a pathway towards a different stable state, which may again be homogeneous or patterned itself \citep{Krause2024,vanderVoort2025}.

Alternatively, when 
\begin{align}
\label{condition: Turing-Hopf bifurcation}
\max_k \operatorname{Tr}\left(\mathcal{A}(k;(\bar{u},\bar{v}))\right) = 0 \quad \text{while} \quad
\min_k \operatorname{Det}\left(\mathcal{A}(k;(\bar{u},\bar{v}))\right) > 0,
\end{align}
the eigenvalues form a complex conjugate pair and simultaneously cross the imaginary axis (see Appendix \ref{appendix: Turing and Turing-Hopf}). This corresponds to a Turing-Hopf bifurcation. Such an instability commonly generates spatio-temporal dynamics, including travelling and oscillating patterns, or even chaos \citep{Cross1993,Aranson2002}.

\begin{figure}[t]
    \centering
    \begin{minipage}[b]{0.32\textwidth}
        \centering
        \includegraphics[width=\textwidth]{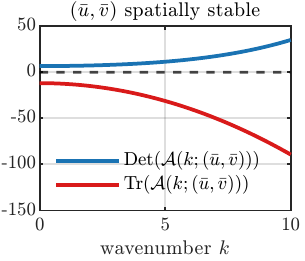}
    \end{minipage}%
    \begin{minipage}[b]{0.32\textwidth}
        \centering
        \includegraphics[width=\textwidth]{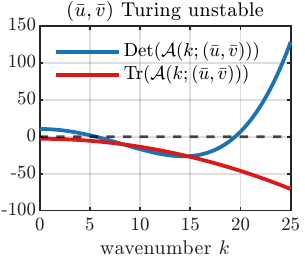}
    \end{minipage}%
    \begin{minipage}[b]{0.32\textwidth}
        \centering
        \includegraphics[width=\textwidth]{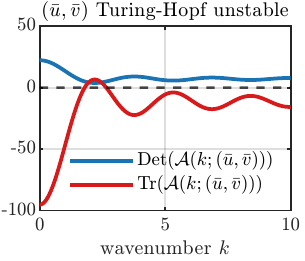}
    \end{minipage}%
\caption{Representative plots of $\operatorname{Det}\left(\mathcal{A}(k;(\bar{u},\bar{v}))\right)$ and $\operatorname{Tr}\left(\mathcal{A}(k;(\bar{u},\bar{v}))\right)$ as functions of the wavenumber $k$ when the homogeneous equilibrium $(\bar{u},\bar{v})$ is spatially stable (left), Turing unstable (middle) and Turing-Hopf unstable (right).}
\label{figure: spatial stability Turing instability wave stability}
\end{figure}

Taken together, the homogeneous equilibrium $(\bar{u},\bar{v})$ is spatially unstable when either
\begin{align}
\label{condition: Turing unstable}
    \min_k\left(\operatorname{Det}\left(\mathcal{A}(k;(\bar{u},\bar{v}))\right)\right) < 0 \qquad \text{while} \qquad \max_k\left(\operatorname{Tr}\left(\mathcal{A}(k;(\bar{u},\bar{v}))\right)\right) < 0,
\end{align}
holds, which corresponds to a Turing instability, or when
\begin{align}
\label{condition: Turing-Hopf unstable}
    \max_k\left(\operatorname{Tr}\left(\mathcal{A}(k;(\bar{u},\bar{v}))\right)\right) > 0 \qquad \text{while} \qquad \min_k\left(\operatorname{Det}\left(\mathcal{A}(k;(\bar{u},\bar{v}))\right)\right) > 0,
\end{align}
holds, which corresponds to a Turing-Hopf instability. Both instability mechanisms may also arise simultaneously in codimension-two bifurcation, but this degenerate case is beyond the scope of our study. The different (in)stability scenarios are illustrated in Figure \ref{figure: spatial stability Turing instability wave stability}.

In Example \ref{example: reaction-diffusion}, we show that 
reaction-diffusion systems can exhibit Turing instabilities, but that Turing-Hopf instabilities cannot occur, even when accounting for cross-diffusion. The same result holds for the non-local one-component model (\ref{model: general one component}), for which the single eigenvalue is real \citep{vanderVoort2026}.

\begin{exmp}
\label{example: reaction-diffusion}
We introduce the spatial operators
\begin{align}
    \mathcal{S}^u[u,v] &= D_1\Delta u + D_2\Delta v,\\
    \mathcal{S}^v[u,v] &= D_3\Delta u + D_4\Delta v,
\end{align}
with $D_1,D_2,D_3,D_4>0$. This choice reduces the general framework (\ref{model: very general two components}) to a general two-component reaction-diffusion system that also includes cross-diffusion:
\begin{align}
\begin{split}
\label{model: reaction-diffusion}
    \dot u &= g^p(u,v) + D_1\Delta u +D_2\Delta v,\\
    \dot v &= g^q(u,v) + D_3\Delta u +D_4\Delta v.
\end{split}
\end{align}
The stability matrix evaluated at an arbitrary homogeneous equilibrium $(\bar{u},\bar{v})$ can be derived to be,
\begin{align}
    \mathcal{A}(k;(\bar{u},\bar{v})) &= \begin{pmatrix} g^p_u(\bar{u},\bar{v}) - D_1k^2 & g^p_v(\bar{u},\bar{v}) - D_2 k^2 \\
    g^q_u(\bar{u},\bar{v}) - D_3 k^2 & g^q_v(\bar{u},\bar{v}) - D_4k^2 \end{pmatrix}.
\end{align}
Temporal stability is ensured when,
\begin{align}
\label{example: first condition temp stab}
    0 &> g^p_u(\bar{u},\bar{v}) + g^q_v(\bar{u},\bar{v}),\\
\label{example: second condition temp stab}
    0 &< g^p_u(\bar{u},\bar{v})g^q_v(\bar{u},\bar{v})-g^p_v(\bar{u},\bar{v})g^q_u(\bar{u},\bar{v}),   
\end{align}
while well-posedness requires,
\begin{align}
\label{example: condition well pos}
    D_1D_4>D_2D_3.
\end{align}
Furthermore,
\begin{align}
    \operatorname{Tr}\left(\mathcal{A}(k;(\bar{u},\bar{v}))\right) = g^p_u(\bar{u},\bar{v}) + g^q_v(\bar{u},\bar{v}) -(D_1+D_4)k^2,
\end{align}
which is negative for all $k$ by condition (\ref{example: first condition temp stab}). So, two-component reaction-diffusion systems do not exhibit Turing-Hopf instabilities. 

Shifting our focus to Turing instabilities, we note that the determinant equals,
\begin{align}
\label{expression: determinant}
\begin{split}
    &\operatorname{Det}\left(\mathcal{A}(k;(\bar{u},\bar{v}))\right) = \left(D_1D_4-D_2D_3\right)k^4+ g^p_u(\bar{u},\bar{v})g^q_v(\bar{u},\bar{v})-g^p_v(\bar{u},\bar{v})g^q_u(\bar{u},\bar{v})\\ &\quad\quad\quad\quad\quad\quad+\left(D_2g^q_u(\bar{u},\bar{v})+D_3g^p_v(\bar{u},\bar{v})-\left(D_1g^q_v(\bar{u},\bar{v})+D_4g^p_u(\bar{u},\bar{v})\right)\right)k^2,
\end{split}
\end{align}
which is a quadratic polynomial in $k^2$. The constant term and the coefficient of $k^4$ are positive by conditions (\ref{example: second condition temp stab}) and (\ref{example: condition well pos}), respectively. Therefore, a necessary condition for the determinant to take negative values is that the coefficient of $k^2$ is negative, i.e.,
\begin{align}
    D_2g^q_u(\bar{u},\bar{v})+D_3g^p_v(\bar{u},\bar{v}) < D_1g^q_v(\bar{u},\bar{v}) + D_4g^p_u(\bar{u},\bar{v}).
\end{align}
A sufficient condition for the occurrence of a Turing instability can be obtained by requiring the quadratic polynomial in (\ref{expression: determinant}) to have a negative minimum \citep{Kumar2011}.
\end{exmp}

\section{A general non-local framework for two competing populations}
\label{section: a general non-local framework}
In this section, we introduce a subclass of (\ref{model: very general two components}) that models the interactions between two competing populations. The spatial dynamics includes both intra- and interspecific non-local competitive interactions, as well as population spread modelled as diffusion, while non-local facilitation is excluded. For this model configuration, we derive an explicit expression for the stability matrix $\mathcal{A}(k;(u,v))$, as introduced in (\ref{equation: standard two component eigenvalue}). Using this expression, we derive the conditions for temporal stability, show that the system is not ill-posed irrespective of the specific choices of the model functions and parameters, and discuss the possibility of spatial instabilities.

\subsection{The model equations}
We consider a natural extension of the one-component model (\ref{model: general one component}) to a two-component setting, with both local and non-local competitive interactions within and between two distinct populations $p$ and $q$. This extension is a specific configuration of the general framework (\ref{model: very general two components}), obtained by choosing both spatial operators to consist of two non-local integral terms and a Laplacian:
\begin{align}
\begin{split}
\label{model: general two components}
    \frac{\partial u}{\partial t} = &g^p(u,v) - s^{p \rightarrow p}(u) \int \phi^{p \rightarrow p}\left(x'-x\right)\, c^{p \rightarrow p}(u(x',t))\, dx'\\ &- s^{q \rightarrow p}(u) \int \phi^{q \rightarrow p}\left(x'-x\right)\, c^{q \rightarrow p}(v(x',t))\, dx' + D^p \Delta u,\\
    \frac{\partial v}{\partial t} = &g^q(u,v) - s^{q \rightarrow q}(v) \int \phi^{q \rightarrow q}\left(x'-x\right)\, c^{q \rightarrow q}(v(x',t))\, dx'\\ &- s^{p \rightarrow q}(v) \int \phi^{p \rightarrow q}\left(x'-x\right)\, c^{p \rightarrow q}(u(x',t))\, dx' + D^q \Delta v.
\end{split}
\end{align}
The variables $u(x,t)$ and $v(x,t)$ denote the population densities of populations $p$ and $q$, respectively, at the location $x$ and time $t$. The function $g^p$ (respectively $g^q$) represents the local, non-spatial dynamics of population $p$ (respectively $q$). They include both growth and mortality, which may be influenced by the immediate presence of the other population, for example, through competition for space. These functions therefore depend on the densities of both populations. Since we focus on pattern formation driven by competition between the two populations, we exclude local facilitative interspecific interactions. Hence, we require
\begin{align}
\label{condition: only competition}
    g^p_v(u,v)\leq 0, \qquad g^q_u(u,v)\leq0.
\end{align}
Furthermore, model (\ref{model: general two components}) includes four distinct non-local integral terms, each involving three functions: $s^{n \rightarrow m}$, $c^{n \rightarrow m}$ and $\phi^{n \rightarrow m}$ for $n,m \in \{p,q\}$. For the two terms with $n=m$, the non-local interaction represents competition within a population, i.e., intraspecific competition. In contrast, the two terms with $n\neq m$ describe non-local competition between the two populations, i.e., interspecific competition.

The susceptibility function $s^{n \rightarrow m} \geq 0$ represents the sensitivity of population $m$ to non-local competition exerted by population $n$ in its surroundings. This function depends on the density of the affected population $m$, and we assume this dependence to be monotonically increasing. This reflects that areas with higher population densities consist of more individuals who are all susceptible to non-local competition. Mathematically, we impose
\begin{align}
\label{condition: susc increasing}
    s^{n \rightarrow p}_u(u) > 0,
    \qquad
    s^{n \rightarrow q}_v(v) > 0,
    \qquad
    n \in \{p,q\}.
\end{align}
The competitive pressure $c^{n \rightarrow m} \geq 0$ quantifies the competitive impact exerted by population $n$ onto population $m$ through non-local competition. This impact should be greater for larger populations, which exert stronger non-local effects. We therefore assume the competitive pressure exerted by a population to increase monotonically with its density:
\begin{align}
\label{condition: comp press increasing}
    c^{p \rightarrow m}_u(u)>0,
    \qquad
    c^{q \rightarrow m}_v(v)>0,
    \qquad
    m \in \{p,q\}.
\end{align}
When a population is absent, the associated competitive interactions are absent as well. In particular, this means that the competitive susceptibility and exerted pressure of a population should vanish at locations where its population density is zero, i.e., 
\begin{align}
\label{condition: susc and comp press zero at zero}
    s^{n \rightarrow m}(0) = c^{n \rightarrow m}(0) = 0,
    \qquad
    n,m \in \{p,q\}.
\end{align}
The kernel function $\phi^{n \rightarrow m}$ represents the spatial distribution of the competitive pressure that population $n$ exerts onto population $m$. As for the one-component framework (\ref{model: general one component}), we assume this function to be positive (making the non-local interaction competitive), symmetric (assuming a homogeneous terrain), normalized to one (ensuring a finite total competitive pressure, with the value one chosen for analytical convenience), and non-increasing as a function of $|x|$ (reflecting that the competitive impact decreases with the distance from the source); see also \citep{vanderVoort2026}. Finally, population spread is modelled by diffusion, with diffusion coefficient $D^p$ (respectively $D^q$) corresponding to population $p$ (respectively $q$).

Existing studies on two competing populations \citep{Britton1989,Segal2013,Tanzy2015,Ni2018,Andreguetto2021,Simoy2023} have considered models that are special cases of the system (\ref{model: general two components}). In these models, the competitive susceptibility and pressure functions are often assumed to depend linearly on the associated population densities. These simplifying assumptions lack a direct ecological justification. Moreover, it has been shown that non-linear choices for these functions can alter the pattern-forming capabilities and properties of the system \citep{Tanzy2015}. This motivated us to retain generality by leaving the model functions unspecified beyond the assumptions introduced above.

\subsection{Deriving the stability matrix}

All homogeneous equilibria of the model (\ref{model: general two components}) must satisfy
\begin{align}
\begin{split}
\label{equation: homogeneous steady state equations}
    g^p(u,v) &= s^{p \rightarrow p}(u)\,c^{p \rightarrow p}(u)+ s^{q \rightarrow p}(u)\,c^{q \rightarrow p}(v),\\
    g^q(u,v) &= s^{q \rightarrow q}(v)\,c^{q \rightarrow q}(v)+ s^{p \rightarrow q}(v)\,c^{p \rightarrow q}(u). 
\end{split}
\end{align}
We let $(\bar{u},\bar{v})$ be an arbitrary positive homogeneous equilibrium satisfying (\ref{equation: homogeneous steady state equations}), which represents a uniform steady state in which both populations are present. Following the linear stability analysis in Section \ref{subsection: linear stability analysis very general}, we substitute the Fourier ansatz (\ref{equation: Fourier ansatz}) into the model (\ref{model: general two components}) and linearize around $(\bar{u},\bar{v})$. This yields the following equations:
\begin{align}
\begin{split}
    &\omega\, \varepsilon e^{\omega t+ikx} \tilde{u} = g^p(\bar{u},\bar{v})+g^p_u(\bar{u},\bar{v})\,\varepsilon e^{\omega t+ikx}\tilde{u} + g^p_v(\bar{u},\bar{v})\,\varepsilon e^{\omega t+ikx}\tilde{v}\\
    &- \left(s^{p \rightarrow p}(\bar{u})+s^{p \rightarrow p}_u(\bar{u})\,\varepsilon e^{\omega t+ikx} \tilde{u} \right)\left(c^{p \rightarrow p}(\bar{u})+c_u^{p \rightarrow p}(\bar{u})\hat{\phi}^{p \rightarrow p}(k)\,\varepsilon e^{\omega t + ikx} \tilde{u}\right)\\
    &- \left(s^{q \rightarrow p}(\bar{u})+s^{q \rightarrow p}_u(\bar{u})\,\varepsilon e^{\omega t+ikx} \tilde{u} \right)\left(c^{q \rightarrow p}(\bar{v})+c_v^{q \rightarrow p}(\bar{v})\hat{\phi}^{q \rightarrow p}(k)\,\varepsilon e^{\omega t + ikx} \tilde{v}\right)\\
    &- D^p k ^2\,\varepsilon e^{\omega t + ikx} \tilde{u} + \mathcal{O}(\varepsilon^2),
\end{split}
\end{align}
and
\begin{align}
\begin{split}
    &\omega\, \varepsilon e^{\omega t+ikx} \tilde{v} = g^q(\bar{u},\bar{v})+ g^q_v(\bar{u},\bar{v})\,\varepsilon e^{\omega t+ikx}\tilde{v}+g^q_u(\bar{u},\bar{v})\,\varepsilon e^{\omega t+ikx}\tilde{u}\\
    &- \left(s^{q \rightarrow q}(\bar{v})+s^{q \rightarrow q}_v(\bar{v})\,\varepsilon e^{\omega t+ikx} \tilde{v} \right)\left(c^{q \rightarrow q}(\bar{v})+c_v^{q \rightarrow q}(\bar{v})\hat{\phi}^{q \rightarrow q}(k)\,\varepsilon e^{\omega t + ikx} \tilde{v}\right)\\
    &- \left(s^{p \rightarrow q}(\bar{v})+s^{p \rightarrow q}_v(\bar{v})\,\varepsilon e^{\omega t+ikx} \tilde{v} \right)\left(c^{p \rightarrow q}(\bar{u})+c_u^{p \rightarrow q}(\bar{u})\hat{\phi}^{p \rightarrow q}(k)\,\varepsilon e^{\omega t + ikx} \tilde{u}\right)\\
    &- D^q k ^2\,\varepsilon e^{\omega t + ikx} \tilde{v} + \mathcal{O}(\varepsilon^2).
\end{split}
\end{align}
The Fourier transform of the kernel function $\phi^{n \rightarrow m}$, for $n,m \in \{p,q\}$, enters the linearization through the following identity:
\begin{align}
\begin{split}
    \int \phi^{n \rightarrow m}(x'-x)e^{ikx'}dx' &= e^{ikx}\int \phi^{n \rightarrow m}(x'-x)e^{ik(x'-x)}dx'\\ &= e^{ikx}\int \phi^{n \rightarrow m}(y)e^{iky}dy\\ &= e^{ikx}\hat{\phi}^{n \rightarrow m}(k).
\end{split}
\end{align}
Since the homogeneous equilibrium $(\bar{u},\bar{v})$ satisfies (\ref{equation: homogeneous steady state equations}), all $\mathcal{O}(1)$-terms cancel. Hence, the $\mathcal{O}(\varepsilon)$-terms make up the leading order equations. Dividing by $\varepsilon e^{\omega t+ikx}$ and dropping the higher order terms yields the eigenvalue problem (\ref{equation: standard two component eigenvalue}), where the entries of the $2 \times 2$ stability matrix $\mathcal{A}(k;(\bar{u},\bar{v}))$ are given by,
\begin{align}
\begin{split}
\label{matrix: general upperleft}
\mathcal{A}_{11}(k;(\bar{u},\bar{v})) &= g^p_u(\bar{u},\bar{v}) - s_u^{p \rightarrow p}(\bar{u})c^{p \rightarrow p}(\bar{u}) - s^{q \rightarrow p}_u(\bar{u})\,c^{q \rightarrow p}(\bar{v})\\[0.1cm] &\quad\,\,- s^{p \rightarrow p}(\bar{u})c_u^{p \rightarrow p}(\bar{u})\,\hat{\phi}^{p \rightarrow p}(k)- D^p k^2, 
\end{split}\\[0.1cm]
\label{matrix: general upperright}
\mathcal{A}_{12}(k;(\bar{u},\bar{v})) &= g^p_v(\bar{u},\bar{v})- s^{q \rightarrow p}(\bar{u})\,c_v^{q \rightarrow p}(\bar{v})\,\hat{\phi}^{q \rightarrow p}(k), 
\\[0.1cm]
\label{matrix: general lowerleft}
\mathcal{A}_{21}(k;(\bar{u},\bar{v})) &= g^q_u(\bar{u},\bar{v})- s^{p \rightarrow q}(\bar{v})\,c_u^{p \rightarrow q}(\bar{u})\,\hat{\phi}^{p \rightarrow q}(k), 
\\[0.1cm]
\begin{split}
\label{matrix: general lowerright}
\mathcal{A}_{22}(k;(\bar{u},\bar{v})) &= g^q_v(\bar{u},\bar{v}) - s_v^{q \rightarrow q}(\bar{v})c^{q \rightarrow q}(\bar{v}) - s^{p \rightarrow q}_v(\bar{v})\,c^{p \rightarrow q}(\bar{u})\\[0.1cm] &\quad\,\,- s^{q \rightarrow q}(\bar{v})c_v^{q \rightarrow q}(\bar{v})\,\hat{\phi}^{q \rightarrow q}(k)- D^q k^2.
\end{split}
\end{align}

\subsection{Turing and Turing-Hopf instabilities}

\subsubsection{Temporal stability}

Since $g^p_v(\bar{u},\bar{v})\leq 0$ by (\ref{condition: only competition}), $c_v^{q \rightarrow p}(\bar{v}) > 0$ by (\ref{condition: comp press increasing}) and $s^{q \rightarrow p}(\bar{u}) \geq 0$ by assumption, we have $\mathcal{A}_{12}(0;(\bar{u},\bar{v}))\leq 0$. Along the same lines, we can show that $\mathcal{A}_{21}(0;(\bar{u},\bar{v}))\leq 0$. Consequently, for the system (\ref{model: general two components}), the conditions (\ref{condition: temporal stability determinant})-(\ref{condition: temporal stability trace}) for temporal stability of $(\bar{u},\bar{v})$ are equivalent to
\begin{align}
\label{condition: temporal stability trace updated I}
    0 &> \mathcal{A}_{11}(0;(\bar{u},\bar{v})),\\
\label{condition: temporal stability trace updated II}
    0 &> \mathcal{A}_{22}(0;(\bar{u},\bar{v})),\\
\label{condition: temporal stability determinant updated}
    0 &< \operatorname{Det}\left(\mathcal{A}(0;(\bar{u},\bar{v}))\right).
\end{align}
The three conditions (\ref{condition: temporal stability trace updated I})-(\ref{condition: temporal stability determinant updated}) can be expressed explicitly by using the entries of the stability matrix given in (\ref{matrix: general upperleft})-(\ref{matrix: general lowerright}). Whether $(\bar{u},\bar{v})$ satisfies these conditions depends strongly on the specific choices of the model functions in (\ref{model: general two components}). However, since our aim is to identify the mechanisms that drive Turing and Turing-Hopf instabilities, we simply assume $(\bar{u},\bar{v})$ to be temporally stable, and take these conditions as prerequisites.

\subsubsection{Well-posedness}

The necessary requirements (\ref{condition: high-frequency stability determinant})-(\ref{condition: high-frequency stability trace}) for well-posedness are satisfied by the system (\ref{model: general two components}), irrespective of the specific choices of its model functions. This stems from the stabilizing effect of diffusion for large wavenumbers, as we show explicitly in Appendix \ref{appendix: well-posedness}.

\subsubsection{Spatial instabilities}

The homogeneous equilibrium $(\bar{u},\bar{v})$ is Turing unstable if (\ref{condition: Turing unstable}) holds, and Turing-Hopf unstable if (\ref{condition: Turing-Hopf unstable}) holds, with both conditions evaluated using the stability matrix given in (\ref{matrix: general upperleft})-(\ref{matrix: general lowerright}). In principle, the mechanisms underlying these spatial instabilities can be identified by analyzing these conditions in detail. However, this task is technically challenging, since the general system (\ref{model: general two components}) contains 14 unspecified functions, subject only to a limited set of assumptions (see Section \ref{section: a general non-local framework}). Nonetheless, some instability mechanisms may already operate when only a limited number of non-local interactions are included. To identify these mechanisms, we consider a set of simplified versions of the full system, obtained by excluding certain combinations of non-local interactions. Such an approach reduces the number of terms in the model, which makes the stability conditions substantially easier to analyze. Moreover, these reduced settings can correspond to meaningful interaction structures and are therefore of interest in their own right. 

A specific non-local interaction can be switched off by setting its associated susceptibility function to zero. For example, all non-local interspecific interactions can be excluded by setting $s^{p\rightarrow q}(v)=s^{q\rightarrow p}(u)=0$. In this study, we consider three such simplifications: one with one-sided non-local intraspecific competition only (Section \ref{section: separate root zones}), one with one-sided non-local intra- and interspecific competition (Section \ref{section: overlapping root zones}), and one with two-sided non-local interspecific competition (Section \ref{section: only non-local interspecific}). 

\section{A local competitor: niche partitioning in savanna ecosystems}
\label{section: separate root zones}

\subsection{The model equations}

We consider a simplification of the full system (\ref{model: general two components}) with only one non-local competitive interaction, namely intraspecific competition within population $p$. All other non-local interactions are excluded by setting $s^{q \rightarrow p}(u) =  s^{q \rightarrow q}(v)  = s^{p \rightarrow q}(v)  \coloneqq 0$ in (\ref{model: general two components}), which leads to,
\begin{align}
\label{model: local competitor two layer}
\begin{split}
    \frac{\partial u}{\partial t} &= g^p(u,v) - s^{p \rightarrow p}(u) \int \phi^{p \rightarrow p}\left(x'-x\right)\, c^{p \rightarrow p}(u(x',t))\, dx' + D^p \Delta u,\\
    \frac{\partial v}{\partial t} &= g^q(u,v) + D^q \Delta v.
\end{split}
\end{align}
This model is one of the most straightforward extensions of the one-component model (\ref{model: general one component}) to a two-component setting. In comparison to the scalar model, it introduces the additional population $q$ which acts only locally, and is affected only by local interactions.

A possible ecological interpretation of model (\ref{model: local competitor two layer}) is a savanna ecosystem where $u$ represents the biomass density of the woody plant population $p$, while $v$ represents the biomass density of grass population $q$. Since the lateral spread of the root systems of grasses is typically limited, and particularly small compared with that of woody plants \citep{Schenk2002,TumberDavila2022}, the competitive impact of grasses can be reasonably approximated with a local term. Furthermore, following Walter’s classical two-layer hypothesis \citep{Walter1939,Walter1971}, trees can avoid competitive exclusion by grasses, which are competitively dominant in water acquisition in the upper soil layers, by accessing deeper soil water through their deeper root systems \citep{Ward2013,Holdo2023}. Such niche partitioning is especially common on sandy soils, where the extensive root systems of woody plants may primarily affect other woody plants that share similar rooting depths, while having a comparatively smaller effect on grasses, which mainly exploit the shallow soil layers \citep{Case2020}. For savannas on sandy soils, omitting non-local root-mediated competition from woody plants onto grasses may therefore be a reasonable simplification, motivating the application of model (\ref{model: local competitor two layer}). 

\subsection{The stability matrix}
\label{section: first stability matrix}

For an arbitrary positive homogeneous equilibrium $(\bar{u},\bar{v})$ of model (\ref{model: local competitor two layer}), the stability matrix  $\mathcal{A}(k;(\bar{u},\bar{v}))$, with entries given in (\ref{matrix: general upperleft})-(\ref{matrix: general lowerright}), takes the following form,
\begin{align}
    \mathcal{A}(k;(\bar{u},\bar{v})) = \begin{pmatrix} s^{p \rightarrow p}(\bar{u})\left(\gamma^{p\rightarrow p}(\bar{u},\bar{v})-c_u^{p \rightarrow p}(\bar{u})\,
     \hat{\phi}^{p \rightarrow p}(k)\right) - D^pk^2 & g^p_v(\bar{u},\bar{v}) \\ g^q_u(\bar{u},\bar{v}) & g^q_v(\bar{u},\bar{v}) - D^q k^2 \end{pmatrix},
\end{align}
where, for notational convenience, we introduced,
\begin{align}
\label{definition: gamma}
    \gamma^{p\rightarrow p}(u,v) &\coloneqq \left.\frac{\partial}{\partial u_0}\left(\frac{g^p(u_0,v_0)}{s^{p \rightarrow p}(u_0)}\right)\right|_{(u_0,v_0)=(u,v)},
\end{align}
which is well-defined for $u>0$\footnote{For $u>0$, we have $s^{p\rightarrow p}(u)>0$, as follows from combining (\ref{condition: susc increasing}) with (\ref{condition: susc and comp press zero at zero}).}. This function is positive precisely when the ratio of local growth to susceptibility to non-local intraspecific competition within population $p$ increases with the density $u$ of population $p$, while the density $v$ of population $q$ remains fixed. Equivalently, $\gamma^{p\rightarrow p}(u,v)$ is positive if and only if the growth-outpacing-susceptibility mechanism is present for population $p$ \citep{vanderVoort2026}.

The conditions for temporal stability (\ref{condition: temporal stability trace updated I})-(\ref{condition: temporal stability determinant updated}) evaluate to,
\begin{align}
\label{condition: SRZ TS I}
    0 &> \gamma^{p \rightarrow p}(\bar{u},\bar{v})-c_u^{p \rightarrow p}(\bar{u}),\\
\label{condition: SRZ TS II}
    0 &> g^q_v(\bar{u},\bar{v}),\\
\label{condition: SRZ TS III}
    0 &< s^{p \rightarrow p}(\bar{u})g^q_v(\bar{u},\bar{v})\left(\gamma^{p\rightarrow p}(\bar{u},\bar{v})-c_u^{p \rightarrow p}(\bar{u})\right)-g^p_v(\bar{u},\bar{v})g^q_u(\bar{u},\bar{v}).
\end{align}

\subsection{Turing-Hopf instability}

The following proposition establishes that model (\ref{model: local competitor two layer}) does not exhibit Turing-Hopf instabilities.

\begin{proposition}
\label{proposition: two-layer Turing-Hopf}
    A positive homogeneous equilibrium $(\bar{u},\bar{v})$ of (\ref{model: local competitor two layer}) that is both temporally and spatially stable cannot undergo a Turing-Hopf bifurcation.
\end{proposition}

We provide the proof of Proposition \ref{proposition: two-layer Turing-Hopf} and all upcoming propositions in Appendix \ref{appendix: proofs}. Proposition \ref{proposition: two-layer Turing-Hopf} shows that the addition to the one-component non-local framework (\ref{model: general one component}) of a local competitor that is also affected only locally does not give rise to spatio-temporal behaviour through a Turing-Hopf instability.

\subsection{Turing instability}

The following proposition states the conditions under which a Turing instability can occur in model (\ref{model: local competitor two layer}).

\begin{proposition}
\label{proposition: two-layer Turing}
    Let $(\bar{u},\bar{v})$ be an arbitrary positive homogeneous equilibrium of (\ref{model: local competitor two layer}) that is temporally stable. If $g^p_v(\bar{u},\bar{v})=0$ or $g^q_u(\bar{u},\bar{v})=0$, the conditions for a spatial instability in the one-component setting (\ref{model: general one component}) carry over to the two-component setting (\ref{model: local competitor two layer}). That is, for $(\bar{u},\bar{v})$ to be Turing unstable, $D^p$ must be sufficiently small and either,
    \begin{align}
    \label{condition: local competitor two layer GOS}
        \gamma^{p \rightarrow p}(\bar{u},\bar{v}) > 0,
    \end{align}
    or,
    \begin{align}
    \label{condition: local competitor two layer inf}
        \inf_k\hat{\phi}^{p \rightarrow p}(k) < 0,
    \end{align}
    must hold.
    
    On the other hand, if $g^p_v(\bar{u},\bar{v}),g^q_u(\bar{u},\bar{v}) < 0$, the conditions for a Turing instability relax. If both $D^p$ and $D^q$ are sufficiently small, and if
    \begin{align}
    \label{condition: necessary updated}
     \gamma^{p \rightarrow p}(\bar{u},\bar{v})-c^{p \rightarrow p}_u(\bar{u})\inf_k\hat{\phi}^{p \rightarrow p}(k) > \frac{1}{s^{p \rightarrow p}(\bar{u})}\frac{g^p_v(\bar{u},\bar{v})g^q_u(\bar{u},\bar{v})}{g^q_v(\bar{u},\bar{v})},
    \end{align}    
    then $(\bar{u},\bar{v})$ is Turing unstable.
\end{proposition}

The first statement of Proposition \ref{proposition: two-layer Turing} is rather straightforward. When $g^p_v(\bar{u},\bar{v})=0$, the linearized system at $(\bar{u},\bar{v})$ is semi-decoupled, since the linearized $\dot{u}$-equation depends only on $u$ and not on $v$. Moreover, it is equivalent to the linearized $\dot{u}$-equation of the one-component setting, and hence, the same conditions for the occurrence of a Turing instability follow readily. The linearized $\dot{v}$-equation cannot give rise to a Turing instability by itself, as it contains only a single Laplacian as a spatial operator, which inherently stabilizes spatially heterogeneous perturbations in scalar equations. Along the same lines, it can be argued that, when $g^q_u(\bar{u},\bar{v})=0$, the conditions for a Turing instability align with those of the one-component setting.

The second statement of Proposition \ref{proposition: two-layer Turing} is more interesting, and demonstrates that even when neither (\ref{condition: local competitor two layer GOS}) nor (\ref{condition: local competitor two layer inf}) holds, i.e., when neither of the necessary conditions for a Turing instability in the one-component setting (\ref{model: general one component}) is satisfied, a Turing instability can still occur in the two-component model (\ref{model: local competitor two layer}). In other words, even when growth does not outpace susceptibility for population $p$ and the Fourier transform of the single competition kernel is non-negative, a Turing instability can occur that may potentially drive pattern formation. This demonstrates that the simple extension of (\ref{model: general one component}) by including a local competitor that is affected only locally can already enhance the potential for spatial pattern formation. Since real ecosystems typically consist of multiple interacting species, this result may provide a mechanism that contributes to the prevalence of spatial patterns in nature.

A key requirement for this new pathway to Turing instabilities is the inclusion of local interspecific competitive interactions. The otherwise necessary conditions (\ref{condition: local competitor two layer GOS}) and (\ref{condition: local competitor two layer inf}) are relaxed only when $g^p_v(\bar{u},\bar{v}),g^q_u(\bar{u},\bar{v})<0$. Ecologically, this means that both populations must exert a local competitive effect on the other. Such interactions are inherently present in ecosystems, for example, through competition for resources near the stem of a plant and competition for space in savannas.

In the example below, we show that a Turing instability induced by condition (\ref{condition: necessary updated}), with neither (\ref{condition: local competitor two layer GOS}) nor (\ref{condition: local competitor two layer inf}) satisfied, can lead to the formation of stable spatial patterns.

\subsection{A specific example}
\label{section: a specific example}

We consider the two-component diffusive Lotka-Volterra competition model \citep{Cosner1984}, which we adapt by replacing the local intraspecific competitive interaction of population $p$ with a non-local interaction:
\begin{align}
\begin{split}
\label{example model: two layer}
    \dot{u} &= a_p u - b_p uv - \tilde{c}_p u \int \phi^{p \rightarrow p}(x'-x)\,u(x',t)\,dx' +D^p \Delta u,\\
    \dot{v} &= a_q v - b_q uv - c_q v^2 +D^q \Delta v.
\end{split}
\end{align}
All model parameters are strictly positive. The system admits four homogeneous equilibria: the bare soil state $(0,0)$, the $p$-only state $(\frac{a_p}{\tilde{c}_p},0)$, the $q$-only state $(0,\frac{a_q}{c_q})$, and one coexistence state $(\bar{u},\bar{v})$ with both populations present, given by,
\begin{align}
    \bar{u} &= \frac{a_pc_q-a_qb_p}{\tilde{c}_pc_q-b_pb_q},\\
    \bar{v} &= \frac{a_q\tilde{c}_p-a_pb_q}{\tilde{c}_pc_q-b_pb_q}.
\end{align}
This equilibrium is positive and temporally stable if and only if,
\begin{align}
    0 < a_pc_q-a_qb_p,\\
    0 < a_q\tilde{c}_p-a_pb_q,\\
    0 < \tilde{c}_pc_q-b_pb_q.
\end{align}
We assume these conditions to hold. It then follows that,
\begin{align}
    g^p_v(\bar{u},\bar{v}) = -b_p \bar{u} < 0,\\
    g^q_u(\bar{u},\bar{v}) = -b_q \bar{v} < 0.
\end{align}
Hence, by Proposition \ref{proposition: two-layer Turing}, $(\bar{u},\bar{v})$ is Turing unstable when $D^p$ and $D^q$ are sufficiently small and
\begin{align}
    \inf_k\hat{\phi}^{p\rightarrow p}(k) < \frac{b_pb_q}{\tilde{c}_pc_q}.
\end{align}
Since the non-negative kernel function $\phi^{p \rightarrow p}(x)$ is normalized, the Riemann-Lebesgue lemma gives $\lim_{k \rightarrow \pm\infty}\hat{\phi}^{p \rightarrow p}(k) = 0$. Hence, the infimum above is non-positive. Since the right-hand side is strictly positive, the inequality is satisfied irrespective of the specific choice of kernel function. Thus, $(\bar{u},\bar{v})$ is Turing unstable when $D^p$ and $D^q$ are sufficiently small.

From this point forward, we consider the Gaussian competition kernel, given by,
\begin{align}
    \phi^{p\rightarrow p}(x) = \frac{1}{\pi \mu}e^{-\frac{1}{\pi}\frac{x^2}{\mu^2}},
\end{align}
where the parameter $\mu>0$ is the mean interaction distance. Its Fourier transform equals,
\begin{align}
    \hat{\phi}^{p\rightarrow p}(k) = e^{-\frac{\pi}{4}\left(\mu k\right)^2},
\end{align}
which is positive for all wavenumbers $k$. Furthermore, $\gamma^{p\rightarrow p}(u,v)$, as defined in (\ref{definition: gamma}), evaluates to,
\begin{align}
    \gamma^{p\rightarrow p}(u,v) = \frac{\partial}{\partial u}\left(\frac{a_pu-b_puv}{\tilde{c}_pu}\right) = 0.
\end{align}
Thus, neither condition (\ref{condition: local competitor two layer inf}) nor condition (\ref{condition: local competitor two layer GOS}) is satisfied, yet $(\bar{u},\bar{v})$ can be Turing unstable. In contrast, in the subsystem defined by $v(x,t)\coloneqq0$, a Turing instability requires the Fourier transform of $\phi^{p \rightarrow p}(x)$ to attain negative values. This example therefore explicitly demonstrates that the introduction of a local competitor that is affected only locally can drive spatial instabilities in an otherwise stable system.

The associated Turing instabilities can drive the emergence of stable spatial patterns in model (\ref{example model: two layer}). Figure \ref{figure: simulations} shows an example of such a pattern, obtained through numerical integration (see Appendix \ref{appendix: numerical method} for details on the numerical method). The two populations are out of phase, as was the case for all parameter sets tested. This contrasts with other two-component models in which Turing instabilities lead to in-phase patterning \citep{Segal2013,Andreguetto2021}. We attribute this difference to the distinct mechanisms driving pattern formation: in these other models, Turing instabilities are driven by negative values of the Fourier transform of the kernel function, while here pattern formation occurs through the pathway described by the second statement of Proposition \ref{proposition: two-layer Turing}. In the context of a savanna ecosystem, where population $p$ represents woody plants and population $q$ represents grasses, out-of-phase patterning is ecologically plausible, as the two populations compete for shared resources and therefore tend to have lower densities where the other population is abundant.

Moreover, in the patterned state shown in Figure \ref{figure: simulations}, both populations are spatially localized, with their densities approaching zero in the areas where the other population is thriving. Such spatial organization is consistent with the structure of many savannas, where woody plants are typically scattered within a grass layer \citep{Scholes1997,Staver2019}. However, where model (\ref{example model: two layer}) produces regularly spaced patterns, real savanna ecosystems typically exhibit more heterogeneous yet spatially clustered distributions of woody plants \citep{Dohn2017,Staver2019}.

\begin{figure}[t!]
    \centering
    \begin{minipage}{\textwidth}
        \centering
        \includegraphics[width=\textwidth]{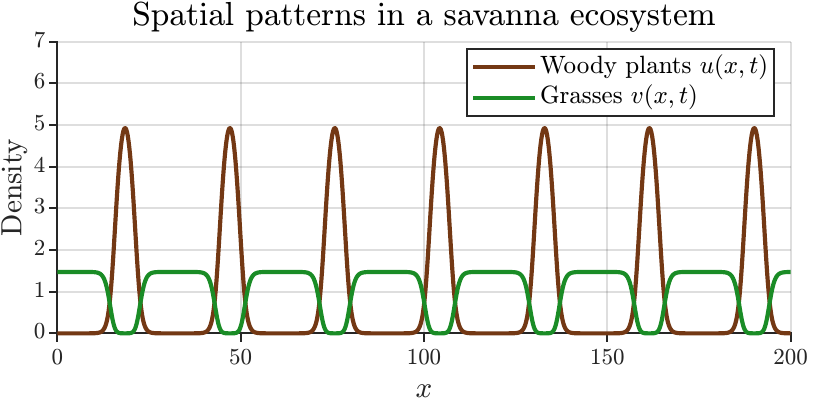}
    \end{minipage}%
\caption{Numerical solution of model (\ref{example model: two layer}) with periodic boundary conditions, starting from the homogeneous equilibrium $(\bar{u},\bar{v})$ perturbed with a small random perturbation. The resulting biomass distribution is patterned, with woody plants and grasses alternating spatially. The corresponding parameter values are $a_p = 9.0$, $b_p = 5.3$, $\tilde{c}_p = 7.8$, $a_q = 8.4$, $b_q = 5.4$, $c_q = 5.7$, $D^p = 3.4$, $D^q = 2.3$ and $\mu = 8.6$. These values serve to demonstrate the instability mechanism and are not based on a specific ecological parametrization.}
\label{figure: simulations}
\end{figure}

\section{A local competitor: toxin release by bacteria}
\label{section: overlapping root zones}

\subsection{The model equations}

We now consider the following model,
\begin{align}
\label{model: local competitor sharing resources}
\begin{split}
    \frac{\partial u}{\partial t} &= g^p(u,v) - s^{p \rightarrow p}(u) \int \phi^{p \rightarrow p}\left(x'-x\right)\, c^{p \rightarrow p}(u(x',t))\, dx'+ D^p \Delta u,\\
    \frac{\partial v}{\partial t} &= g^q(u,v) - s^{p \rightarrow q}(v) \int \phi^{p \rightarrow q}\left(x'-x\right)\, c^{p \rightarrow q}(u(x',t))\, dx' + D^q \Delta v.
\end{split}
\end{align}
In contrast to model (\ref{model: local competitor two layer}), population $p$ now also exerts non-local interspecific competition (onto population $q$), rather than only non-local intraspecific competition (onto itself). Population $q$, in turn, is still only competing locally. In our analysis of model (\ref{model: local competitor sharing resources}), we restrict ourselves to the case in which the two kernel functions are identical:
\begin{align}
    \phi^{p \rightarrow p}(x)=\phi^{p \rightarrow q}(x) = \phi(x).
\end{align}
This simplifying assumption allows us to obtain clear analytical results while the model retains an ecologically meaningful interpretation. In particular, identical kernel functions imply that the shape and range of the non-local interactions are determined solely by the population exerting the interaction, i.e., population $p$. This is referred to as a non-additive interaction range \citep{Andreguetto2021}. Under this assumption, model (\ref{model: local competitor sharing resources}) can, for example, describe a system of two interacting bacterial populations in which only population $p$ releases a toxin that spreads through the domain and negatively affects both populations \citep{Granato2019,Andreguetto2021}.

An alternative ecological interpretation of model (\ref{model: local competitor sharing resources}) is competition for resources between woody plants and grasses in a savanna on clayey soil. Compared with sandy soils, woody plants on clayey soils tend to be less deeply rooted, resulting in greater overlap between the vertical root zones of woody plants and grasses \citep{Case2020}. This greater overlap makes it relevant to account for the non-local, root-mediated resource competition exerted by woody plants onto grasses. However, unlike the bacterial example, root-mediated competition involves additive interaction ranges, meaning that the range of a non-local interaction depends on the influence ranges of both interacting populations \citep{Andreguetto2021}. Indeed, two woody plants compete as long as their root systems overlap, resulting in an interaction range of approximately twice the one-sided spread of their root systems. By contrast, the interaction range of the non-local impact of woody plants on grasses is determined by the woody plants' root systems alone, since the interaction range of grasses is approximated by a local limit. Hence, the kernel function $\phi^{p \rightarrow p}(x)$ must have a larger interaction range than $\phi^{p \rightarrow q}(x)$. The two kernel functions are therefore nonidentical in the savanna interpretation, which consequently falls outside the scope of our analysis, where we assume equal kernel functions.

\subsection{The stability matrix}

For any positive homogeneous equilibrium $(\bar{u},\bar{v})$ of model (\ref{model: local competitor sharing resources}), the stability matrix $\mathcal{A}(k;(\bar{u},\bar{v}))$, as defined in (\ref{matrix: general upperleft})-(\ref{matrix: general lowerright}), is given by,
\begin{align}
\begin{split}
\label{stability matrix II}
    &\mathcal{A}(k;(\bar{u},\bar{v})) =\\ &\begin{pmatrix} s^{p \rightarrow p}(\bar{u})\left(\gamma^{p\rightarrow p}(\bar{u},\bar{v})-c_u^{p \rightarrow p}(\bar{u})\hat{\phi}(k)\right) - D^pk^2 & g^p_v(\bar{u},\bar{v}) \\ g^q_u(\bar{u},\bar{v}) - s^{p \rightarrow q}(\bar{v})\,c_u^{p \rightarrow q}(\bar{u})\,
     \hat{\phi}(k) & s^{p \rightarrow q}(\bar{v})\gamma^{p \rightarrow q}(\bar{u},\bar{v}) - D^q k^2 \end{pmatrix}.
\end{split}
\end{align}
Here, $\gamma^{p \rightarrow p}(u,v)$ is as defined in (\ref{definition: gamma}), while 
\begin{align}
    \gamma^{p \rightarrow q}(u,v) \coloneqq \left.\frac{\partial}{\partial v_0}\left(\frac{g^q(u_0,v_0)}{s^{p \rightarrow q}(v_0)}\right)\right|_{(u_0,v_0)=(u,v)}.
\end{align}
This function is well-defined for $v>0$, by the same arguments that establish that $\gamma^{p \rightarrow p}(u,v)$ is well-defined for $u>0$ in Section \ref{section: first stability matrix}.

The conditions for temporal stability (\ref{condition: temporal stability trace updated I})-(\ref{condition: temporal stability determinant updated}) reduce to,
\begin{align}
\label{condition: temporal stability trace 1 sharing resources}
    0 &> \gamma^{p \rightarrow q}(\bar{u},\bar{v}),\\
\label{condition: temporal stability trace 2 sharing resources}
    0 &> \gamma^{p \rightarrow p}(\bar{u},\bar{v})-c_u^{p \rightarrow p}(\bar{u}),\\
\begin{split}
\label{condition: temporal stability determinant sharing resources}
    0 &< s^{p \rightarrow q}(\bar{v})s^{p \rightarrow p}(\bar{u})\left(\gamma^{p \rightarrow p}(\bar{u},\bar{v})-c_u^{p \rightarrow p}(\bar{u})\right)\gamma^{p \rightarrow q}(\bar{u},\bar{v})\\
    &\quad\,\,- g^p_v(\bar{u},\bar{v})\left(g^q_u(\bar{u},\bar{v})-s^{p \rightarrow q}(\bar{v})c_u^{p \rightarrow q}(\bar{u})\right).
\end{split}
\end{align}

\subsection{Turing-Hopf instability}

Model (\ref{model: local competitor sharing resources}) can exhibit Turing-Hopf instabilities, unlike model (\ref{model: local competitor two layer}), as we demonstrate explicitly for a specific model configuration in Section \ref{section: travelling patterns}. Hence, a system with a single local and a single non-local competitor can already exhibit Turing-Hopf instabilities, when the non-local competitor exerts both non-local intra- and interspecific competition.

Nonetheless, Turing-Hopf instabilities can be excluded under certain conditions, as established by the following proposition.

\begin{proposition}
\label{proposition: no Turing Hopf overlapping root zones}
A positive homogeneous equilibrium $(\bar{u},\bar{v})$ of model (\ref{model: local competitor sharing resources}) with identical kernel functions that is both temporally and spatially stable cannot undergo a Turing-Hopf bifurcation if at least one of the following conditions holds:
\begin{enumerate}[(i)]
    \item $g^p_v(\bar{u},\bar{v})=0$;
    \item $\displaystyle\inf_k \hat{\phi}(k) = 0$;
    \item $\gamma^{p\rightarrow p}(\bar{u},\bar{v}) > 0$ and $D^p<D^q$.
\end{enumerate}
\end{proposition}

The first condition in Proposition \ref{proposition: no Turing Hopf overlapping root zones} follows from the decoupling of the linearized system when $g^p_v(\bar{u},\bar{v})=0$, as discussed in the context of the first statement of Proposition \ref{proposition: two-layer Turing}. The second condition is less straightforward: it implies that the Fourier transform of the kernel function must take negative values for a Turing-Hopf bifurcation to occur. The third condition shows that Turing-Hopf bifurcations are also excluded when the growth-outpacing-susceptibility mechanism is present for population $p$ and this population spreads more slowly than population $q$. All three conditions prevent a Turing-Hopf bifurcation because they ensure that the trace of the stability matrix can vanish only for wavenumbers at which the determinant is negative, implying that $(\bar{u},\bar{v})$ is no longer spatially stable (since it is Turing unstable). We have not identified a clear ecological interpretation of why the conditions in Proposition \ref{proposition: no Turing Hopf overlapping root zones} exclude the emergence of moving patterns through a Turing-Hopf instability.

\subsection{Turing instability}

For model (\ref{model: local competitor two layer}), the second statement of Proposition \ref{proposition: two-layer Turing} shows that, in the absence of the pattern-forming mechanisms already operating in the one-component setting (\ref{model: general one component}), bi-directional local interspecific competition is necessary for $(\bar{u},\bar{v})$ to be Turing unstable. Moreover, this requirement is sufficient when both diffusion coefficients are sufficiently small and condition (\ref{condition: necessary updated}) holds. Here, we establish an analogous result for model (\ref{model: local competitor sharing resources}) with identical kernel functions.

\begin{proposition}
\label{proposition: Turing overlapping root zones}
Let $(\bar{u},\bar{v})$ be a positive homogeneous equilibrium of (\ref{model: local competitor sharing resources}) with identical kernel functions that is temporally stable. Furthermore, assume that
\begin{align}
\label{condition: Turing sharing resources}
    \inf_k \hat{\phi}(k) = 0 \quad \text{and} \quad \gamma^{p \rightarrow p}(\bar{u},\bar{v}) \leq 0.
\end{align}
Then the conditions
\begin{align}
\label{condition I}
    0 &> s^{p \rightarrow p}(\bar{u}) s^{p \rightarrow q}(\bar{v})\gamma^{p \rightarrow p}(\bar{u},\bar{v})\gamma^{p\rightarrow q}(\bar{u},\bar{v})-g^p_v(\bar{u},\bar{v})g^q_u(\bar{u},\bar{v}),\\
\label{condition II}
    0 &< g^p_v(\bar{u},\bar{v})c_u^{p \rightarrow q}(\bar{u}) - s^{p \rightarrow p}(\bar{u})c_u^{p \rightarrow p}(\bar{u}) \gamma^{p \rightarrow q}(\bar{u},\bar{v}),
\end{align}
are necessary for $(\bar{u},\bar{v})$ to be Turing unstable. They are sufficient when both $D^p$ and $D^q$ are sufficiently small.
\end{proposition}

\begin{corollary}
\label{corollary: Turing overlapping root zones}
Under the assumptions of Proposition \ref{proposition: Turing overlapping root zones}, the conditions
\begin{align}
    g^p_v(\bar{u},\bar{v}) < 0,\\
    g^q_u(\bar{u},\bar{v}) < 0,
\end{align}
are necessary for $(\bar{u},\bar{v})$ to be Turing unstable.
\end{corollary}

In Section \ref{example II}, we apply Proposition \ref{proposition: Turing overlapping root zones} and Corollary \ref{corollary: Turing overlapping root zones} to a specific model configuration.

\subsection{A specific example}

\subsubsection{Turing instabilities}
\label{example II}

As in Section \ref{section: a specific example}, we start from the two-component diffusive Lotka-Volterra competition model \citep{Cosner1984}, now adapting it by including non-local intra- and interspecific competition exerted by population $p$ as additional terms:
\begin{align}
\begin{split}
\label{example model: toxins II}
    \dot{u} &= a_p u - b_p uv - c_pu^2 - \tilde{c}_p u \int \phi(x'-x)\,u(x',t)\,dx' +D^p \Delta u,\\
    \dot{v} &= a_qv -b_quv- c_q v^2 - \tilde{b}_qv\int\phi(x'-x)\,u(x',t)\,dx'+D^q\Delta v. 
\end{split}
\end{align}
All parameters are assumed to be strictly positive. The model admits the coexistence equilibrium
\begin{align}
    \bar{u} &= \frac{a_pc_q-a_qb_p}{(c_p+\tilde{c}_p)c_q-b_p(b_q+\tilde{b}_q)},\\
    \bar{v} &= \frac{a_q(\tilde{c}_p+c_p)-a_p(b_q+\tilde{b}_q)}{(c_p+\tilde{c}_p)c_q-b_p(b_q+\tilde{b}_q)},
\end{align}
which is positive and temporally stable if and only if the following three conditions hold,
\begin{align}
\label{Example III: temporal stability I}
    0 &< a_pc_q-a_qb_p,\\
\label{Example III: temporal stability II}
    0 &< a_q(c_p+\tilde{c}_p)-a_p(b_q+\tilde{b}_q),\\
\label{Example III: temporal stability III}
    0 &< (c_p+\tilde{c}_p)c_q-b_p(b_q+\tilde{b}_q).
\end{align}
We consider parameter combinations for which these conditions are satisfied. We first choose a kernel function $\phi(x)$ with a non-negative Fourier transform, for example the Gaussian kernel (see Appendix \ref{appendix: Gaussian kernel}), such that $\inf_k \hat{\phi}(k) = 0$. It then follows from Proposition \ref{proposition: no Turing Hopf overlapping root zones} that a positive homogeneous equilibrium that is both temporally and spatially stable cannot undergo a Turing-Hopf bifurcation. 

Moreover,
\begin{align}
\label{Example III: gamma negative}
    \gamma^{p \rightarrow p}(\bar{u},\bar{v}) = \frac{\partial}{\partial u}\left.\left(\frac{a_p u - b_p uv- c_pu^2}{\tilde{c}_p u}\right)\right|_{(u,v)=(\bar{u},\bar{v})} = -\frac{c_p}{\tilde{c}_p}< 0,
\end{align}
such that Proposition \ref{proposition: Turing overlapping root zones} yields two necessary conditions for $(\bar{u},\bar{v})$ to undergo a Turing instability:
\begin{align}
\label{Example III: Turing necessary I}
    0 &> c_pc_q-b_pb_q,\\
\label{Example III: Turing necessary II}
    0 &< \tilde{c}_pc_q-b_p\tilde{b}_q.
\end{align}
For Parameter Set 1 in Table \ref{table: representative parameter sets}, both conditions are satisfied. Proposition \ref{proposition: Turing overlapping root zones} then ensures that $(\bar{u},\bar{v})$ is Turing unstable when $D^p$ and $D^q$ are sufficiently small. 

Nonetheless, conditions (\ref{Example III: Turing necessary I})-(\ref{Example III: Turing necessary II}) are not necessarily satisfied when the positivity and temporal stability restrictions in (\ref{Example III: temporal stability I})-(\ref{Example III: temporal stability III}) hold. For example, for Parameter Set 2 in Table \ref{table: representative parameter sets},
\begin{align}
    c_pc_q-b_pb_q = 27.93 > 0,
\end{align}
and hence the first necessary condition fails. It follows from Proposition \ref{proposition: Turing overlapping root zones} that $(\bar{u},\bar{v})$ cannot undergo a Turing instability, regardless of how small $D^p$ and $D^q$ are chosen. 

\begin{table}[t]
    \centering
    \caption{Example parameter sets for model (\ref{example model: toxins II}). The parameter values are chosen to illustrate the instability mechanisms rather than being obtained through an ecological parametrization procedure.}
    \label{table: representative parameter sets}
    \begin{tabular}{lccc}
        \toprule
        Parameter & Set 1 & Set 2
                  & Set 3 \\
        \midrule
        $a_p$  & 7.9 & 8.4 & 9.6 \\
        $b_p$  & 3.2 & 1.8 & 0.39 \\
        $c_p$  & 1.2 & 8.7 & 0.80 \\
        $\tilde{c}_p$ & 8.8 & 3.5 & 9.3 \\
        $a_q$  & 9.9 & 4.4 & 8.3 \\
        $b_q$  & 9.2 & 1.4 & 0.11 \\
        $c_q$ & 7.3 & 3.5 & 0.72 \\
        $\tilde{b}_q$  & 1.4 & 3.0 & 8.5 \\
        $D^p$  & - & - & 7.4 \\
        $D^q$ & - & - & 0.14 \\
        $\mu$ & - & - & 8.6 \\
        \bottomrule
    \end{tabular}
\end{table}

\subsubsection{Turing-Hopf instabilities}
\label{section: travelling patterns}

\begin{figure}[t!]
    \centering
    \begin{minipage}[b]{0.484\textwidth}
        \centering
        \includegraphics[width=\textwidth]{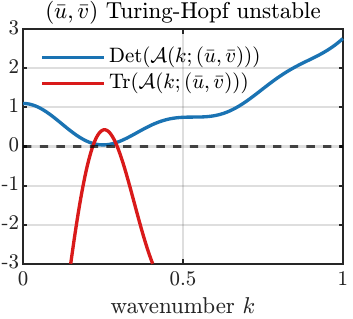}
    \end{minipage}%
    \hspace{0.15cm}
    \begin{minipage}[b]{0.49\textwidth}
        \centering
        \includegraphics[width=\textwidth]{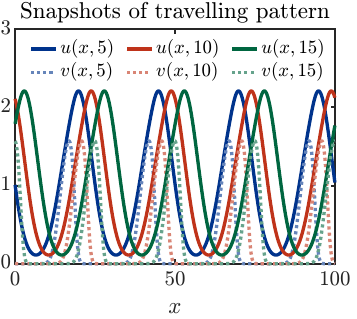}
    \end{minipage}%
\caption{The left panel shows $\operatorname{Det}\left(\mathcal{A}(k;(\bar{u},\bar{v}))\right)$ and $\operatorname{Tr}\left(\mathcal{A}(k;(\bar{u},\bar{v}))\right)$ as functions of $k$ for Parameter Set 3 in Table \ref{table: representative parameter sets}. The determinant is strictly positive, while the trace takes positive values over some finite range of wavenumbers. Hence, the equilibrium $(\bar{u},\bar{v})$ is Turing-Hopf unstable. In the right panel, we show snapshots of the corresponding numerical simulation, which displays a travelling pattern.}
\label{figure: tracedet plot + simulation}
\end{figure}

\begin{figure}[b!]
    \centering
    \begin{minipage}[b]{0.49\textwidth}
        \centering
        \includegraphics[width=\textwidth]{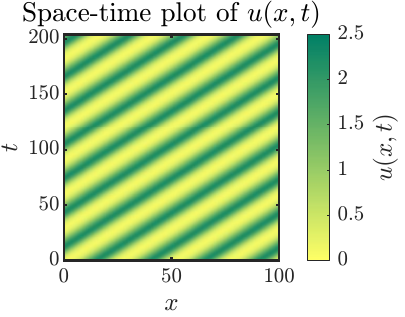}
    \end{minipage}%
    \hspace{0.15cm}
    \begin{minipage}[b]{0.49\textwidth}
        \centering
        \includegraphics[width=\textwidth]{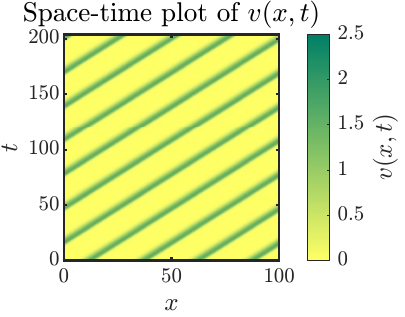}
    \end{minipage}%
\caption{Space-time plots of both $u(x,t)$ (left) and $v(x,t)$ (right), showing the travelling pattern.}
\label{figure: spacetime plots}
\end{figure}

Secondly, we consider model (\ref{example model: toxins II}) with a top-hat kernel, given by,
\begin{align}
    \phi(x) = \frac{1}{4\mu}\mathbbm{1}_{[-2\mu,2\mu]}(x),
\end{align}
where $\mu > 0$ is the mean interaction distance. The Fourier transform of this kernel takes negative values, so $\inf_k \hat{\phi}(k)<0$ (see Appendix \ref{appendix: top-hat kernel}). Moreover, $\gamma^{p \rightarrow p}(\bar{u},\bar{v}) < 0$ by (\ref{Example III: gamma negative}) and $g^p_v(\bar{u},\bar{v}) = -b_p \bar{u} <0$. Thus, the conditions in Proposition \ref{proposition: no Turing Hopf overlapping root zones} that would exclude a Turing-Hopf bifurcation are not satisfied. Indeed, as we show below,  model (\ref{example model: toxins II}) with a top-hat kernel can exhibit a Turing-Hopf instability.

For Parameter Set 3 in Table \ref{table: representative parameter sets}, the equilibrium $(\bar{u},\bar{v})$ satisfies (\ref{Example III: temporal stability I})-(\ref{Example III: temporal stability III}), and is therefore positive and temporally stable. The determinant and trace of the associated stability matrix $\mathcal{A}(k;(\bar{u},\bar{v}))$ are shown as functions of the wavenumber $k$ in the left panel of Figure \ref{figure: tracedet plot + simulation}. The determinant is positive for all $k$, while the trace becomes positive over a finite range of wavenumbers. Thus, the equilibrium $(\bar{u},\bar{v})$ is Turing-Hopf unstable. Numerical simulations subject to periodic boundary conditions starting from $(\bar{u},\bar{v})$ with a small perturbation converge to a travelling pattern with constant speed. We show snapshots of this structure in the right panel of Figure \ref{figure: tracedet plot + simulation}, and space-time plots of $u(x,t)$ and $v(x,t)$ in Figure \ref{figure: spacetime plots}. This example demonstrates that even a simple system with a single local and a single non-local competitor can already generate moving patterns. We note that the direction of the motion depends on the initial condition.

\section{Non-local interspecific competition as the only non-local interaction}
\label{section: only non-local interspecific}

In Section \ref{section: overlapping root zones}, we found that the introduction of non-local interspecific competition into model (\ref{model: local competitor two layer}) (resulting in model (\ref{model: local competitor sharing resources})) enables Turing-Hopf instabilities. This raises the question of whether non-local interspecific competition alone is sufficient to drive these instabilities, or whether they arise from the interplay between both non-local intra- and interspecific competition. A related question is whether Turing instabilities can occur when all non-local competitive interactions are interspecific. To address these questions, we set $s^{p \rightarrow p}(u) = s^{q \rightarrow q}(v) = 0$ in the general model (\ref{model: general two components}) to exclude all non-local intraspecific interactions. This yields the following system:
\begin{align}
\label{model: cross competition only}
\begin{split}
    \frac{\partial u}{\partial t} &= g^p(u,v) - s^{q \rightarrow p}(u) \int \phi^{q \rightarrow p}\left(x'-x\right)\, c^{q \rightarrow p}(v(x',t))\, dx' + D^p \Delta u,\\
    \frac{\partial v}{\partial t} &= g^q(u,v) - s^{p \rightarrow q}(v) \int \phi^{p \rightarrow q}\left(x'-x\right)\, c^{p \rightarrow q}(u(x',t))\, dx' + D^q \Delta v.
\end{split}
\end{align}
The following proposition establishes that model (\ref{model: cross competition only}) cannot exhibit Turing-Hopf bifurcations.

\begin{proposition}
\label{proposition: no Turing Hopf interspecific competition}
    A positive homogeneous equilibrium $(\bar{u},\bar{v})$ of model (\ref{model: cross competition only}) that is temporally stable cannot undergo a Turing-Hopf bifurcation.
\end{proposition}

The next proposition further excludes the possibility of Turing bifurcations in this model.

\begin{proposition}
\label{proposition: no Turing interspecific competition}
    A positive homogeneous equilibrium $(\bar{u},\bar{v})$ of model (\ref{model: cross competition only}) that is temporally stable cannot undergo a Turing bifurcation.
\end{proposition}

A previous study demonstrated that neither Turing nor Turing-Hopf bifurcations can occur in the non-local diffusive Lotka-Volterra competition model with a Laplace kernel when all non-local interactions are interspecific \citep{Ni2018}. Propositions \ref{proposition: no Turing Hopf interspecific competition} and \ref{proposition: no Turing interspecific competition} extend this result to the general class of non-local models described by (\ref{model: general two components}), which allows for non-linear functional forms and a wide range of kernel functions. Combined with the results of Sections \ref{section: separate root zones} and \ref{section: overlapping root zones}, these findings show that neither non-local intraspecific nor non-local interspecific competition alone can give rise to Turing-Hopf instabilities, but that their interplay can drive the formation of moving patterns through a Turing-Hopf instability.

\section{Discussion}

In this work, we studied the conditions under which non-local competitive interactions can drive Turing and Turing-Hopf instabilities in two-population systems. To this end, we introduced the general framework (\ref{model: general two components}), in which two populations interact through both local and non-local, as well as intra- and interspecific competition. We derived the corresponding stability matrix, which contains the principal diagnostics for determining the presence of pattern-forming instabilities. Since the associated instability analysis of the full two-component system is technically demanding, we focused on the occurrence of pattern-forming instabilities in three ecologically meaningful reductions, obtained by selectively excluding certain combinations of non-local interactions. The mechanisms that drive spatial instabilities in the resulting subsettings are also expected to operate in the full model.

We first considered model (\ref{model: local competitor two layer}), in which only one population exerts competition non-locally. This non-local interaction is intraspecific, meaning that it only affects the population exerting it. Proposition \ref{proposition: two-layer Turing-Hopf} establishes that Turing-Hopf instabilities cannot occur in this model. Proposition \ref{proposition: two-layer Turing} further establishes that the two mechanisms driving Turing instabilities in the one-component non-local framework (\ref{model: general one component}), namely growth-outpacing-susceptibility and competitive pressure zones, can also generate these instabilities in this two-component model. Remarkably, Turing instabilities can also arise when neither of these mechanisms is active, provided that (i) local interspecific competition acts in both directions, and (ii) both diffusion coefficients $D^p$ and $D^q$ are sufficiently small. Thus, extending model (\ref{model: general one component}) by adding a second population that interacts only locally reveals an additional pathway to Turing instabilities. In Section \ref{section: a specific example}, we demonstrate through an example that a Turing instability arising through this pathway can lead to the formation of stable spatial patterns.

Next, we examined model (\ref{model: local competitor sharing resources}), which extends model (\ref{model: local competitor two layer}) by including non-local interspecific competition exerted by the non-local competitor. To obtain clear analytical results, we assumed that the kernel functions describing the shape and extent of the non-local interactions are identical, corresponding to a non-additive interaction range \citep{Andreguetto2021}. Unlike model (\ref{model: local competitor two layer}), this model exhibits Turing-Hopf instabilities, which may lead to travelling patterns with constant speed. This is particularly interesting because such instabilities cannot occur in two-component reaction-diffusion systems unless additional mechanisms, such as advection, are included \citep{Siero2015,Villar-Sepúlveda2023,Vignal2025}. Hence, the occurrence of Turing-Hopf instabilities in this model is a direct consequence of the non-local interactions. Nonetheless, these instabilities are not guaranteed to occur: Proposition \ref{proposition: no Turing Hopf overlapping root zones} establishes several conditions under which they can be excluded.

Furthermore, Proposition \ref{proposition: Turing overlapping root zones} and Corollary \ref{corollary: Turing overlapping root zones} show that the additional pathway to Turing instabilities identified for model (\ref{model: local competitor two layer}) also occurs in model (\ref{model: local competitor sharing resources}). Similarly, this instability mechanism requires local interspecific competition to act in both directions. This result is surprising because the model already includes one-sided interspecific competition as a non-local interaction, yet removing the corresponding local interspecific interaction prevents this mechanism from operating. Hence, model outcomes can differ significantly depending on whether local interactions are simply replaced by non-local ones or whether non-local interspecific interactions are introduced as additional terms. Including local and non-local interspecific competition simultaneously is typically ecologically plausible. For example, in bacterial populations, interspecific competition through toxin release should be non-local, while local interspecific competition for space also remains relevant.

Finally, we considered model (\ref{model: cross competition only}), which includes only non-local interspecific competitive interactions, to investigate whether the Turing-Hopf instabilities in model (\ref{model: local competitor sharing resources}) could arise from non-local interspecific competition alone. Proposition \ref{proposition: no Turing Hopf interspecific competition} and Proposition \ref{proposition: no Turing interspecific competition} establish that this model cannot exhibit Turing-Hopf or Turing instabilities, respectively. These results extend similar findings for the non-local diffusive Lotka-Volterra competition model with an exponential kernel \citep{Ni2018} to our broader framework, which allows for non-linear functional forms and a wide range of kernel functions. 

Taken together, the results for the three models suggest that neither non-local interspecific nor non-local intraspecific competition alone is sufficient to give rise to Turing-Hopf instabilities. Such instabilities become possible only when both non-local intraspecific and interspecific interactions are present, indicating that their interplay is necessary for generating the spatio-temporal dynamics associated with Turing-Hopf instabilities. 

What remains to be done is a systematic analysis of the mechanisms that can generate Turing and Turing-Hopf instabilities in the full two-component framework (\ref{model: general two components}). The mechanisms identified in the three models studied in this work provide a starting point for this analysis. Nonetheless, additional mechanisms may arise when all types of non-local competitive interactions act simultaneously.

Moreover, the two-component framework (\ref{model: general two components}) could be extended to account for three or more interacting populations. Such extensions would allow us to investigate how more complex interaction structures, as found in real ecosystems, affect the occurrence of pattern-forming instabilities. However, given the complexity of the instability analysis for the two-component framework, such a study is likely to be technically challenging. We therefore anticipate that it may require a fundamentally different approach.

Lastly, we focussed primarily on deriving conditions under which Turing and Turing-Hopf bifurcations can or cannot occur, without investigating their nature, i.e., whether they are super- or subcritical. Supercritical bifurcations generate small-amplitude stable patterns just beyond the bifurcation point \citep{vanderStelt2013}. By contrast, subcritical bifurcations initiate the formation of unstable patterns, which act as a transient towards other structures that may themselves be patterned or homogeneous \citep{Krause2024,vanderVoort2025}. One way to distinguish between these cases is to derive the so-called Landau coefficient of the associated amplitude equation near the bifurcation point \citep{vanderStelt2013,Paulau2014,Doelman2019}. Its sign determines whether the pattern-forming bifurcation is super- or subcritical. It would be interesting to investigate how this sign depends on the model functions, although this is again a technically demanding task.

\begin{appendices}

\section{Kernels}

\subsection{Gaussian kernel}
\label{appendix: Gaussian kernel}
The Gaussian kernel reads,
\begin{align}
    \phi(x) = \frac{1}{\pi \mu}e^{-\frac{1}{\pi}\frac{x^2}{\mu^2}}.
\end{align}
Here, the parameter $\mu>0$ depicts the mean interaction distance. Its Fourier transform can be calculated to be,
\begin{align}
    \hat{\phi}(k) = e^{-\frac{\pi}{4}\mu^2 k^2},
\end{align}
which is strictly positive for all wavenumbers $k$. 

\subsection{Top-hat kernel}
\label{appendix: top-hat kernel}
The top-hat kernel reads,
\begin{align}
    \phi(x) = \frac{1}{4\mu}\mathbbm{1}_{[-2\mu,2\mu]}(x).
\end{align}
Here, the parameter $\mu>0$ depicts the mean interaction distance. Its Fourier transform for $k \neq 0$ can be calculated to be,
\begin{align}
    \hat{\phi}(k) = \frac{\sin\left(2\mu k\right)}{2\mu k},
\end{align}
while $\hat{\phi}(0) = 1$. This Fourier transform is negative on countably many intervals of $\mathbb{R}$.

\section{Proofs}
\label{appendix: proofs}

\subsection{Pattern-forming instabilities of homogeneous equilibria in two-component systems}
\label{appendix: Turing and Turing-Hopf}

\begin{theorem}
\label{theorem: Turing and wave}
    Both eigenvalues of the real-valued $2 \times 2$-matrix $\mathcal{A}(k;(\bar{u},\bar{v}))$ have a negative real part if and only if both,
    \begin{align}
        \operatorname{Tr}\left(\mathcal{A}(k;(\bar{u},\bar{v}))\right) < 0 \quad \text{and} \quad \operatorname{Det}\left(\mathcal{A}(k;(\bar{u},\bar{v}))\right) >0,
    \end{align}
    hold. If $\displaystyle\min_k\operatorname{Det}\left(\mathcal{A}(k;(\bar{u},\bar{v}))\right)$ becomes negative while $\operatorname{Tr}\left(\mathcal{A}(k;(\bar{u},\bar{v}))\right)$ remains negative as a bifurcation parameter is varied, one of the two real eigenvalues becomes positive. If $\displaystyle\max_k\operatorname{Tr}\left(\mathcal{A}(k;(\bar{u},\bar{v}))\right)$ becomes positive while $\operatorname{Det}\left(\mathcal{A}(k;(\bar{u},\bar{v}))\right)$ remains positive as a bifurcation parameter is varied, a pair of complex conjugate eigenvalues crosses the imaginary axis and acquires a positive real part.
\end{theorem}

\begin{proof}
For the real-valued $2 \times 2$-matrix,
\begin{align}
    \mathcal{A}(k;(\bar{u},\bar{v})) = \begin{pmatrix} \mathcal{A}_{11}(k;(\bar{u},\bar{v})) & \mathcal{A}_{12}(k;(\bar{u},\bar{v})) \\ \mathcal{A}_{21}(k;(\bar{u},\bar{v})) & \mathcal{A}_{22}(k;(\bar{u},\bar{v})) \end{pmatrix},
\end{align}
the eigenvalues follow from solving,
\begin{align}
    0 &= \omega^2 - \operatorname{Tr}\left(\mathcal{A}(k;(\bar{u},\bar{v}))\right)\omega  + \operatorname{Det}\left(\mathcal{A}(k;(\bar{u},\bar{v}))\right).
\end{align}
This quadratic equation yields a closed-form expression for the two eigenvalues:
\begin{align}
    \omega_\pm(k;(\bar{u},\bar{v})) &= \frac{\operatorname{Tr}\left(\mathcal{A}(k;(\bar{u},\bar{v}))\right)\pm \sqrt{\left(\operatorname{Tr}\left(\mathcal{A}(k;(\bar{u},\bar{v}))\right)\right)^2-4 \,\operatorname{Det}\left(\mathcal{A}(k;(\bar{u},\bar{v}))\right)}}{2}.
\end{align}
First, we consider the wavenumbers $k$ that adhere to,
\begin{align}
\left(\operatorname{Tr}\left(\mathcal{A}(k;(\bar{u},\bar{v}))\right)\right)^2 \geq 4 \,\operatorname{Det}\left(\mathcal{A}(k;(\bar{u},\bar{v}))\right).
\end{align}
Under this assumption both eigenvalues are real. If $\operatorname{Tr}\left(\mathcal{A}(k;(\bar{u},\bar{v}))\right) \geq 0$, we have $\omega_+(k;(\bar{u},\bar{v})) \geq 0$. Hence, $\operatorname{Tr}\left(\mathcal{A}(k;(\bar{u},\bar{v}))\right)<0$ is a necessary requirement for both eigenvalues to have a negative real part. Moreover, this condition directly ensures that $\omega_-(k;(\bar{u},\bar{v}))<0$, while $\omega_+(k;(\bar{u},\bar{v}))<0$ if and only if $\operatorname{Det}\left(\mathcal{A}(k;(\bar{u},\bar{v}))\right)>0$. When $\operatorname{Det}\left(\mathcal{A}(k;(\bar{u},\bar{v}))\right)$ crosses zero from above, $\omega_+(k;(\bar{u},\bar{v}))$ switches its sign and becomes positive.

Secondly, we consider the case,
\begin{align}
\left(\operatorname{Tr}\left(\mathcal{A}(k;(\bar{u},\bar{v}))\right)\right)^2 < 4 \,\operatorname{Det}\left(\mathcal{A}(k;(\bar{u},\bar{v}))\right),
\end{align}
which requires $\operatorname{Det}\left(\mathcal{A}(k;(\bar{u},\bar{v}))\right) > 0$. The eigenvalues now form a complex conjugate pair with real part given by,
\begin{align}
    \text{Re}\left(\omega_\pm(k;(\bar{u},\bar{v}))\right) = \frac{\operatorname{Tr}\left(\mathcal{A}(k;(\bar{u},\bar{v}))\right)}{2}.
\end{align}
Thus, both eigenvalues have a negative real part if and only if $\operatorname{Tr}\left(\mathcal{A}(k;(\bar{u},\bar{v}))\right)<0$, and when $\operatorname{Tr}\left(\mathcal{A}(k;(\bar{u},\bar{v}))\right)$ crosses zero from below, both eigenvalues cross the imaginary axis, resulting in a positive real part for both.

The two cases considered are mutually exclusive, which completes the proof.
\end{proof}

\subsection{Well-posedness of model (\ref{model: general two components})}
\label{appendix: well-posedness}

\begin{lemma}
    Model (\ref{model: general two components}) suppresses the growth of perturbations with arbitrarily large wavenumbers.
\end{lemma}

\begin{proof}
    For any $n,m \in \{p,q\}$, the kernel $\phi^{n\rightarrow m}(x)$ is normalized, so the Riemann-Lebesgue lemma yields $\lim_{k \rightarrow \pm\infty}\hat{\phi}^{n\rightarrow m}(k) = 0$. Using the expression for the stability matrix in (\ref{matrix: general upperleft})-(\ref{matrix: general lowerright}), it follows that
    \begin{align}
        \lim_{k \rightarrow \pm\infty}\mathcal{A}_{11}(k;(\bar{u},\bar{v})) &= -\infty,\\
        \lim_{k \rightarrow \pm\infty}\mathcal{A}_{12}(k;(\bar{u},\bar{v})) &= g^p_v(\bar{u},\bar{v}),\\
        \lim_{k \rightarrow \pm\infty}\mathcal{A}_{21}(k;(\bar{u},\bar{v})) &= g^q_u(\bar{u},\bar{v}),\\
        \lim_{k \rightarrow \pm\infty}\mathcal{A}_{22}(k;(\bar{u},\bar{v})) &= -\infty.
    \end{align}
    Hence, the trace and determinant of the stability matrix satisfy,
    \begin{align}
    &\lim_{k \rightarrow \pm\infty} \operatorname{Tr}\left(\mathcal{A}(k;(\bar{u},\bar{v}))\right) = -\infty < 0,\\
    &\lim_{k \rightarrow \pm\infty} \operatorname{Det}\left(\mathcal{A}(k;(\bar{u},\bar{v}))\right) = \infty > 0.
    \end{align}
    This proves that the growth of perturbations with arbitrarily large wavenumbers is suppressed.
\end{proof}

\subsection{Proof of Proposition \ref{proposition: two-layer Turing-Hopf}}
\label{appendix: proof of proposition two-layer Turing-Hopf}

\begingroup
\renewcommand{\theproposition}{5.1}
\begin{proposition}
\label{proposition: two-layer Turing-Hopf appendix}
    A positive homogeneous equilibrium $(\bar{u},\bar{v})$ of (\ref{model: local competitor two layer}) that is both temporally and spatially stable cannot undergo a Turing-Hopf bifurcation.
\end{proposition}
\endgroup

\begin{proof}
We assume the contrary and let $k = k_c$ be the critical wavenumber associated with the Turing-Hopf bifurcation. Then, $\operatorname{Tr}\left(\mathcal{A}(k_c)\right) = 0$, while $\operatorname{Tr}\left(\mathcal{A}(k)\right) \leq 0$ for all other wavenumbers. This yields,
\begin{align}
    \mathcal{A}_{11}(k_c;(\bar{u},\bar{v}))=-\mathcal{A}_{22}(k_c;(\bar{u},\bar{v})),
\end{align}
and consequently,
\begin{align}
\begin{split}
    \operatorname{Det}\left(\mathcal{A}(k_c;(\bar{u},\bar{v}))\right) &= -\left(\mathcal{A}_{22}(k_c;(\bar{u},\bar{v}))\right)^2-\mathcal{A}_{12}(k_c;(\bar{u},\bar{v})) \mathcal{A}_{21}(k_c;(\bar{u},\bar{v}))\\ &= -\left(g^q_v(\bar{u},\bar{v})-D^qk_c^2\right)^2-g^p_v(\bar{u},\bar{v})g^q_u(\bar{u},\bar{v}) < 0,
\end{split}
\end{align}
where the last inequality follows from $g^p_v(\bar{u},\bar{v}),g^q_u(\bar{u},\bar{v}) \leq 0$ by (\ref{condition: only competition}), and from $g^q_v(\bar{u},\bar{v}) < 0$ by (\ref{condition: SRZ TS II}), since $(\bar{u},\bar{v})$ is assumed to be temporally stable. Hence, by the continuity of $\operatorname{Det}\left(\mathcal{A}(k;(\bar{u},\bar{v}))\right)$ as a function of $k$, there exists a non-empty interval of wavenumbers for which $\operatorname{Det}\left(\mathcal{A}(k;(\bar{u},\bar{v}))\right)$ is negative. So, $(\bar{u},\bar{v})$ is Turing unstable, which contradicts the assumption that $(\bar{u},\bar{v})$ is spatially stable.
\end{proof}

\subsection{Proof of Proposition \ref{proposition: two-layer Turing}}
\label{appendix: proof of proposition two-layer Turing}

\begingroup
\renewcommand{\theproposition}{5.2}
\begin{proposition}
\label{proposition: two-layer Turing appendix}
    Let $(\bar{u},\bar{v})$ be an arbitrary positive homogeneous equilibrium of (\ref{model: local competitor two layer}) that is temporally stable. If $g^p_v(\bar{u},\bar{v})=0$ or $g^q_u(\bar{u},\bar{v})=0$, the conditions for a spatial instability in the one-component setting (\ref{model: general one component}) carry over to the two-component setting (\ref{model: local competitor two layer}). That is, for $(\bar{u},\bar{v})$ to be Turing unstable, $D^p$ must be sufficiently small and either,
    \begin{align}
    \tag{5.7}
        \gamma^{p \rightarrow p}(\bar{u},\bar{v}) > 0,
    \end{align}
    or,
    \begin{align}
    \tag{5.8}
        \inf_k\hat{\phi}^{p \rightarrow p}(k) < 0,
    \end{align}
    must hold.
    
    On the other hand, if $g^p_v(\bar{u},\bar{v}),g^q_u(\bar{u},\bar{v}) < 0$, the conditions for a Turing instability relax. If both $D^p$ and $D^q$ are sufficiently small, and if
    \begin{align}
    \tag{5.9}
     \gamma^{p \rightarrow p}(\bar{u},\bar{v})-c^{p \rightarrow p}_u(\bar{u})\inf_k\hat{\phi}^{p \rightarrow p}(k) > \frac{1}{s^{p \rightarrow p}(\bar{u})}\frac{g^p_v(\bar{u},\bar{v}) g^q_u(\bar{u},\bar{v})}{g^q_v(\bar{u},\bar{v})},
    \end{align}    
    then $(\bar{u},\bar{v})$ is Turing unstable.
\end{proposition}
\endgroup

\begin{proof}
First, we assume that $g^p_v(\bar{u},\bar{v}) = 0$ and/or $g^q_u(\bar{u},\bar{v}) = 0$. Then,
\begin{align}
    \operatorname{Det}\left(\mathcal{A}(k;(\bar{u},\bar{v}))\right)
    &= \mathcal{A}_{11}(k;(\bar{u},\bar{v}))\mathcal{A}_{22}(k;(\bar{u},\bar{v})).
\end{align}
At $k=0$, both $\mathcal{A}_{11}(k;(\bar{u},\bar{v}))$ and $\mathcal{A}_{22}(k;(\bar{u},\bar{v}))$ are negative due to the restrictions imposed by temporal stability (\ref{condition: temporal stability trace updated I})-(\ref{condition: temporal stability trace updated II}). Moreover, 
\begin{align}
\label{expression for A_22}
    \mathcal{A}_{22}(k;(\bar{u},\bar{v})) = g^q_v(\bar{u},\bar{v})-D^qk^2 = \mathcal{A}_{22}(0;(\bar{u},\bar{v}))-D^q k^2 < 0,
\end{align}
i.e., $\mathcal{A}_{22}(k;(\bar{u},\bar{v}))$ remains negative for all $k$. Consequently, at the onset of a Turing instability, $\mathcal{A}_{11}(k;\bar{u},\bar{v}))$ must equal zero at the critical wavenumber $k=k_c$. We have,
\begin{align}
\label{expression for A_11}
    \mathcal{A}_{11}(k;\bar{u},\bar{v})) = s^{p \rightarrow p}(\bar{u})\left(\gamma^{p\rightarrow p}(\bar{u},\bar{v})-c^{p \rightarrow p}_u(\bar{u})\hat{\phi}^{p \rightarrow p}(k)\right)-D^pk^2,
\end{align}
which has the same structure as the dispersion relation (\ref{equation: dispersion relation}) of the one-component non-local framework (\ref{model: general one component}). Hence, the same conclusions apply, and we conclude that a Turing instability requires $D^p$ to be sufficiently small and that either (\ref{condition: local competitor two layer GOS}) or (\ref{condition: local competitor two layer inf}) must hold.

Next, we consider $g^p_v(\bar{u},\bar{v}),g^q_u(\bar{u},\bar{v}) < 0$. Under these assumptions, the determinant equals
\begin{align}
    \operatorname{Det}\left(\mathcal{A}(k;(\bar{u},\bar{v}))\right)
    &= \mathcal{A}_{11}(k;(\bar{u},\bar{v}))\mathcal{A}_{22}(k;(\bar{u},\bar{v})) - g^p_v(\bar{u},\bar{v})g^q_u(\bar{u},\bar{v}).
\end{align}
The off-diagonal elements $g^p_v(\bar{u},\bar{v})$ and $g^q_u(\bar{u},\bar{v})$ contribute a $k$-independent term with negative sign. Consequently, for the determinant to take negative values, the product of the diagonal terms $\mathcal{A}_{11}(k;(\bar{u},\bar{v}))$ and $\mathcal{A}_{22}(k;(\bar{u},\bar{v}))$ must be sufficiently small. 

As in the first part of the proof, $\mathcal{A}_{11}(0;(\bar{u},\bar{v})),\mathcal{A}_{22}(0;(\bar{u},\bar{v}))<0$ follows from temporal stability, and $\mathcal{A}_{22}(k;(\bar{u},\bar{v}))$ becomes more negative as $|k|$ increases. Hence, at the onset of a Turing instability, $\mathcal{A}_{11}(k;(\bar{u},\bar{v}))$ must be negative for all $k$. Indeed, if $\mathcal{A}_{11}(k;(\bar{u},\bar{v})) = 0$ for some $k = k_0$, then
\begin{align}
        \operatorname{Det}\left(\mathcal{A}(k_0;(\bar{u},\bar{v}))\right)
    &= -g^p_v(\bar{u},\bar{v}) g^q_u(\bar{u},\bar{v}) < 0,
\end{align}
which implies that $(\bar{u},\bar{v})$ is already Turing unstable. Therefore, increasing $\mathcal{A}_{11}(k;(\bar{u},\bar{v}))$ and $\mathcal{A}_{22}(k;(\bar{u},\bar{v}))$, i.e., making these terms less negative, promotes the occurrence of a Turing instability. Smaller values of $D^p$ and $D^q$ increase $\mathcal{A}_{11}(k;(\bar{u},\bar{v}))$ and $\mathcal{A}_{22}(k;(\bar{u},\bar{v}))$, respectively, for all $k$ (see (\ref{expression for A_11}) and (\ref{expression for A_22})). Hence, a Turing instability becomes more likely when $D^p$ and $D^q$ are small.

Setting both $D^p$ and $D^q$ equal to their minimum value, i.e., zero, yields a necessary requirement for the determinant to be able to take negative values:
\begin{align}
     \gamma^{p\rightarrow p}(\bar{u},\bar{v})-c^{p \rightarrow p}_u(\bar{u})\inf_k\hat{\phi}^{p \rightarrow p}(k) > \frac{1}{s^{p \rightarrow p}(\bar{u})}\frac{g^p_v(\bar{u},\bar{v}) g^q_u(\bar{u},\bar{v})}{g^q_v(\bar{u},\bar{v})},
\end{align}
This condition has the same structure as the necessary condition for pattern formation in the one-component framework (i.e., (\ref{condition: necessary})), and becomes sufficient when $D^p$ and $D^q$ are sufficiently small. Importantly, however, the lower bound on the right-hand side is negative rather than zero, since $g^p_v(\bar{u},\bar{v}),g^q_u(\bar{u},\bar{v})<0$ and $g^q_v(\bar{u},\bar{v})<0$ by (\ref{condition: temporal stability trace updated II}). Consequently, the conditions for a Turing instability are relaxed.
\end{proof}

\subsection{Proof of Proposition \ref{proposition: no Turing Hopf overlapping root zones}}

\begingroup
\renewcommand{\theproposition}{6.1}
\begin{proposition}
\label{proposition: no Turing Hopf overlapping root zones appendix}
A positive homogeneous equilibrium $(\bar{u},\bar{v})$ of model (\ref{model: local competitor sharing resources}) with identical kernel functions that is both temporally and spatially stable cannot undergo a Turing-Hopf bifurcation if at least one of the following conditions holds:
\begin{enumerate}[(i)]
    \item $g^p_v(\bar{u},\bar{v})=0$;
    \item $\displaystyle\inf_k \hat{\phi}(k) = 0$;
    \item $\gamma^{p\rightarrow p}(\bar{u},\bar{v}) > 0$ and $D^p<D^q$.
\end{enumerate}
\end{proposition}
\endgroup

\begin{proof}
Let $(\bar{u},\bar{v})$ be a positive homogeneous equilibrium that is both temporally and spatially stable. We argue by contradiction and assume that this equilibrium undergoes a Turing-Hopf bifurcation with associated critical wavenumber $k_c$, while at least one of the conditions (i)-(iii) holds. By the definition of a Turing-Hopf bifurcation, $\operatorname{Tr}(\mathcal{A}(k_c;(\bar{u},\bar{v})))=0$, and thus,
\begin{align}
\label{appendix revisit}
    \mathcal{A}_{11}(k_c;(\bar{u},\bar{v})) = - \mathcal{A}_{22}(k_c;(\bar{u},\bar{v})).
\end{align}
Since $(\bar{u},\bar{v})$ is temporally stable, we have $\gamma^{p \rightarrow q}(\bar{u},\bar{v}) < 0$ by (\ref{condition: temporal stability trace 1 sharing resources}). Hence,
\begin{align}
    \mathcal{A}_{22}(k;(\bar{u},\bar{v})) = \gamma^{p \rightarrow q}(\bar{u},\bar{v}) - D^qk^2 < 0,
\end{align}
for all $k$. So, in particular, $\mathcal{A}_{22}(k_c;(\bar{u},\bar{v}))<0$. As a result, by (\ref{appendix revisit}), we have $\mathcal{A}_{11}(k_c;(\bar{u},\bar{v}))>0$.

We first consider condition (i) and set $g^p_v(\bar{u},\bar{v})=0$. Then $\mathcal{A}_{12}(\bar{u},\bar{v}) = 0$, and, consequently, 
\begin{align}
    \operatorname{Det}{(\mathcal{A}(k_c;(\bar{u},\bar{v}))} = \mathcal{A}_{11}(k_c;(\bar{u},\bar{v}))\mathcal{A}_{22}(k_c;(\bar{u},\bar{v})) <0.
\end{align}
Thus, $(\bar{u},\bar{v})$ is Turing unstable which contradicts the assumption that it is spatially stable. This proves the first statement.

Next, we consider condition (ii) and assume $\inf_k \hat{\phi}(k) = 0$. By (\ref{condition: only competition}), we have $g^p_v(\bar{u},\bar{v})\leq0$ which directly implies that $\mathcal{A}_{12}(\bar{u},\bar{v}) \leq 0$. Furthermore,
\begin{align}
    \mathcal{A}_{21}(k;(\bar{u},\bar{v})) = g^q_u(\bar{u},\bar{v}) - s^{p \rightarrow q}(\bar{v})c_u^{p \rightarrow q}(\bar{u}) \hat{\phi}(k),
\end{align}
with $g^q_u(\bar{u},\bar{v})\leq0$ by (\ref{condition: only competition}), $s^{p \rightarrow q}(\bar{v})\geq 0$ by its definition as a susceptibility function and $c_u^{p \rightarrow q}(\bar{u}) \geq 0$ by (\ref{condition: comp press increasing}). Hence, since $\inf_k \hat{\phi}(k) = 0$, we have $\mathcal{A}_{21}(k;(\bar{u},\bar{v})) \leq 0$ for all $k$. Consequently,
\begin{align}
    \operatorname{Det}{(\mathcal{A}(k_c;(\bar{u},\bar{v}))} = \mathcal{A}_{11}(k_c;(\bar{u},\bar{v}))\mathcal{A}_{22}(k_c;(\bar{u},\bar{v})) - \mathcal{A}_{12}(\bar{u},\bar{v})\mathcal{A}_{21}(k_c;(\bar{u},\bar{v})) <0.
\end{align}
Thus, $(\bar{u},\bar{v})$ is again Turing unstable, yet was assumed to be spatially stable. This contradiction proves the second statement.

Finally, we consider condition (iii) and set both $\gamma^{p \rightarrow p}(\bar{u},\bar{v})>0$ and $D^p<D^q$. Substituting the explicit expressions for $\mathcal{A}_{11}(k_c,(\bar{u},\bar{v}))$ and $\mathcal{A}_{22}(k_c,(\bar{u},\bar{v}))$ from (\ref{stability matrix II}) into (\ref{appendix revisit}) gives,
    \begin{align}
        \hat{\phi}(k_c) = \frac{s^{p \rightarrow p}(\bar{u})\gamma^{p \rightarrow p}(\bar{u},\bar{v})+s^{p \rightarrow q}(\bar{v})\gamma^{p \rightarrow q}(\bar{u},\bar{v})-\left(D^p+D^q\right)k_c^2}{s^{p \rightarrow p}(\bar{u})c_u^{p \rightarrow p}(\bar{u})}.
    \end{align}
The denominator is positive since $c_u^{p \rightarrow p}(\bar{u}) > 0$ by (\ref{condition: comp press increasing}), and $s^{p \rightarrow p}(\bar{u})>0$ by combining (\ref{condition: susc increasing}) with $\bar{u}>0$. Using this expression we can eliminate $\hat{\phi}(k_c)$ from the determinant:
\begin{align}
\label{determinant useful}
    \operatorname{Det}(\mathcal{A}(k_c;(\bar{u},\bar{v}))) = \eta k_c^4 + \theta k_c^2 + \zeta,
\end{align}
where,
\begin{align}
    \eta &\coloneqq -\left(D^q\right)^2,\\
    \theta &\coloneqq 2D^qs^{p \rightarrow q}(\bar{v})\gamma^{p \rightarrow q}(\bar{u},\bar{v})
- \left(D^p+D^q\right)g^p_v(\bar{u},\bar{v}) \frac{s^{p \rightarrow q}(\bar{v}) c_u^{p \rightarrow q}(\bar{u})}
    {s^{p \rightarrow p}(\bar{u}) c_u^{p \rightarrow p}(\bar{u})}, \\
\begin{split}
\zeta &\coloneqq  
- s^{p \rightarrow q}(\bar{v})\gamma^{p \rightarrow q}(\bar{u},\bar{v})
  \left(
    s^{p \rightarrow q}(\bar{v})\gamma^{p \rightarrow q}(\bar{u},\bar{v})
    - g^p_v(\bar{u},\bar{v}) \frac{s^{p \rightarrow q}(\bar{v}) c_u^{p \rightarrow q}(\bar{u})}
    {s^{p \rightarrow p}(\bar{u}) c_u^{p \rightarrow p}(\bar{u})} 
  \right) \\
&\quad
+ g^p_v(\bar{u},\bar{v})\gamma^{p \rightarrow p}(\bar{u},\bar{v})\frac{s^{p \rightarrow q}(\bar{v}) c_u^{p \rightarrow q}(\bar{u})}
{s^{p \rightarrow p}(\bar{u}) c_u^{p \rightarrow p}(\bar{u})} - g^p_v(\bar{u},\bar{v}) g^q_u(\bar{u},\bar{v}).
\end{split}
\end{align}
Clearly, $\eta<0$ holds. Furthermore, we can bound $\theta$ from above as follows,
\begin{align}
\label{bound I}
    \theta \leq 2D^q\left(s^{p \rightarrow q}(\bar{v})\gamma^{p \rightarrow q}(\bar{u},\bar{v})- g^p_v(\bar{u},\bar{v}) \frac{s^{p \rightarrow q}(\bar{v}) c_u^{p \rightarrow q}(\bar{u})}
    {s^{p \rightarrow p}(\bar{u}) c_u^{p \rightarrow p}(\bar{u})}\right) \eqqcolon \theta_\text{bound},
\end{align}
using that $D^p < D^q$ by assumption, $g^p_v(\bar{u},\bar{v})\leq0$ by (\ref{condition: only competition}), $s^{p \rightarrow p}(\bar{u}),s^{p \rightarrow q}(\bar{v})\geq 0$ by their definition as susceptibility functions and $c_u^{p \rightarrow p}(\bar{u}),c_u^{p \rightarrow q}(\bar{u}) \geq 0$ by (\ref{condition: comp press increasing}). Since $(\bar{u},\bar{v})$ is assumed to be temporally stable, we can use the condition (\ref{condition: temporal stability determinant sharing resources}) to bound $\theta_\text{bound}$ as follows,
\begin{align}
\label{bound II}
    \theta_\text{bound} < \frac{2D^q}{s^{p \rightarrow p}(\bar{u}) c_u^{p \rightarrow p}(\bar{u})}\left( s^{p \rightarrow p}(\bar{u})s^{p \rightarrow q}(\bar{v})\gamma^{p \rightarrow p}(\bar{u},\bar{v})\gamma^{p \rightarrow q}(\bar{u},\bar{v})-g^p_v(\bar{u},\bar{v})g^q_u(\bar{u},\bar{v})\right).
\end{align}
The first term in the brackets is negative because $\gamma^{p \rightarrow p}(\bar{u},\bar{v}) > 0$ by assumption and because $\gamma^{p \rightarrow q}(\bar{u},\bar{v}) < 0$ by temporal stability (see (\ref{condition: temporal stability trace 1 sharing resources})). The second term is non-positive since $g^p_v(\bar{u},\bar{v}),g^q_u(\bar{u},\bar{v}) \leq 0$ by (\ref{condition: only competition}). Thus, $\theta_\text{bound} < 0$, and therefore $\theta < 0$.

Finally, we turn to $\zeta$. Its first term contains the bracket-structure we recognize from $\theta_\text{bound}$, which we have shown to be negative. Its prefactor is positive, because $\gamma^{p \rightarrow q}(\bar{u},\bar{v}) < 0$ by temporal stability (see (\ref{condition: temporal stability trace 1 sharing resources})) and because $s^{p \rightarrow q}(\bar{v})>0$ by combining (\ref{condition: susc increasing}) with $\bar{v}>0$. Hence, the first term of $\zeta$ is negative.

The remaining two terms of $\zeta$ are both non-positive, which follows from  the bounds $g^p_v(\bar{u},\bar{v}),g^q_u(\bar{u},\bar{v})\leq0$ and $s^{p \rightarrow p}(\bar{u}),s^{p \rightarrow q}(\bar{v}),c_u^{p \rightarrow p}(\bar{u}),c_u^{p \rightarrow q}(\bar{u}),\gamma^{p \rightarrow p}(\bar{u},\bar{v}) > 0$, which we have all used and explained above. Thus, $\zeta < 0$ holds.

To summarize, all three coefficients $\eta$, $\theta$ and $\zeta$ in (\ref{determinant useful}) are strictly negative, which implies that $\operatorname{Det}\left(\mathcal{A}(k_c;(\bar{u},\bar{v})\right)<0$. Hence, $(\bar{u},\bar{v})$ is Turing unstable, which contradicts that this equilibrium is spatially stable. This proves the third and final statement.
\end{proof}

\subsection{Proof of Proposition \ref{proposition: Turing overlapping root zones}}

\begingroup
\renewcommand{\theproposition}{6.2}
\begin{proposition}
\label{proposition: Turing overlapping root zones appendix}
Let $(\bar{u},\bar{v})$ be a positive homogeneous equilibrium of (\ref{model: local competitor sharing resources}) with identical kernel functions that is temporally stable. Furthermore, assume that
\begin{align}
\tag{6.8}
    \inf_k \hat{\phi}(k) = 0 \quad \text{and} \quad \gamma^{p \rightarrow p}(\bar{u},\bar{v}) \leq 0.
\end{align}
Then the conditions
\begin{align}
\tag{6.9}
    0 &> s^{p \rightarrow p}(\bar{u}) s^{p \rightarrow q}(\bar{v})\gamma^{p \rightarrow p}(\bar{u},\bar{v})\gamma^{p\rightarrow q}(\bar{u},\bar{v})-g^p_v(\bar{u},\bar{v})g^q_u(\bar{u},\bar{v}),\\
\tag{6.10}
    0 &< g^p_v(\bar{u},\bar{v})c_u^{p \rightarrow q}(\bar{u}) - s^{p \rightarrow p}(\bar{u})c_u^{p \rightarrow p}(\bar{u}) \gamma^{p \rightarrow q}(\bar{u},\bar{v}),
\end{align}
are necessary for $(\bar{u},\bar{v})$ to be Turing unstable. They are sufficient when both $D^p$ and $D^q$ are sufficiently small.
\end{proposition}
\endgroup

\begin{proof}

We assume that $(\bar{u},\bar{v})$ is a positive, temporally stable homogeneous equilibrium, and that 
(\ref{condition: Turing sharing resources}) holds. By Proposition \ref{proposition: no Turing Hopf overlapping root zones}, $(\bar{u},\bar{v})$ is not Turing-Hopf unstable since $\inf_k \hat{\phi}(k) = 0$. The determinant of the stability matrix, with entries as given in (\ref{stability matrix II}), equals
\begin{align}
\begin{split}
\label{determinant appendix}
    &\text{Det}\left(\mathcal{A}(k;(\bar{u},\bar{v}))\right) = s^{p\rightarrow q}(\bar{v})\left(g^p_v(\bar{u},\bar{v})c_u^{p \rightarrow q}(\bar{u})-s^{p\rightarrow p}(\bar{u})c_u^{p \rightarrow p}(\bar{u})\gamma^{p \rightarrow q}(\bar{u},\bar{v})\right)\hat{\phi}(k)\\&+\left(-D^ps^{p \rightarrow q}(\bar{v})\gamma^{p \rightarrow q}(\bar{u},\bar{v})-D^qs^{p \rightarrow p}(\bar{u})\left(\gamma^{p \rightarrow p}(\bar{u},\bar{v})-c_u^{p \rightarrow p}(\bar{u})\hat{\phi}(k)\right)\right)k^2 \\&+D^pD^qk^4+ s^{p\rightarrow p}(\bar{u})\gamma^{p \rightarrow p}(\bar{u},\bar{v})s^{p\rightarrow q}(\bar{v})\gamma^{p \rightarrow q}(\bar{u},\bar{v})-g^p_v(\bar{u},\bar{v})g^q_u(\bar{u},\bar{v})
\end{split}
\end{align}
Since $(\bar{u},\bar{v})$ is temporally stable, we have $\gamma^{p \rightarrow q}(\bar{u},\bar{v})<0$ by (\ref{condition: temporal stability trace 1 sharing resources}). Moreover, we have $s^{p\rightarrow q}(\bar{v}) > 0$ by (\ref{condition: susc increasing}) and $\bar{v}>0$. Hence, the term proportional to  $D^p k^2$ is positive. For the term proportional to $D^qk^2$ , we use (\ref{condition: Turing sharing resources}) and (\ref{condition: comp press increasing}), to obtain,
\begin{align}
    \sup_k \left(\gamma^{p \rightarrow p}(\bar{u},\bar{v})-c_u^{p \rightarrow p}(\bar{u})\hat{\phi}(k)\right) = \gamma^{p \rightarrow p}(\bar{u},\bar{v})-c_u^{p \rightarrow p}(\bar{u})\inf_k\hat{\phi}(k) = \gamma^{p \rightarrow p}(\bar{u},\bar{v}) \leq 0.
\end{align}
Because $s^{p\rightarrow p}(\bar{u}) \geq 0$ by its definition as a susceptibility function, we find the term proportional to $D^qk^2$ to be non-negative. Finally, the term $D^pD^qk^4$ is naturally non-negative itself. Thus, all terms in the determinant (\ref{determinant appendix}) that depend on the diffusion coefficients $D^p$ and $D^q$ are non-negative for every $k$. Consequently, if $(\bar{u},\bar{v})$ is Turing unstable, the determinant evaluated at $D^p=D^q=0$ must be negative for at least some range of wavenumbers. Conversely, if the determinant with $D^p=D^q=0$ is negative over some range of wavenumbers, then the full determinant (\ref{determinant appendix}) also takes negative values, provided that both $D^p$ and $D^q$ are sufficiently small, marking $(\bar{u},\bar{v})$ as Turing unstable. 

Setting $D^p = D^q = 0$ in (\ref{determinant appendix}) gives,
\begin{align}
\begin{split}
\label{determinant appendix II}
    &\text{Det}\left(\mathcal{A}_{D^p=D^q=0}(k;(\bar{u},\bar{v})\right) = \xi + \sigma \hat{\phi}(k),
\end{split}
\end{align}
where,
\begin{align}
    \xi &\coloneqq s^{p\rightarrow p}(\bar{u})\gamma^{p \rightarrow p}(\bar{u},\bar{v})s^{p\rightarrow q}(\bar{v})\gamma^{p \rightarrow q}(\bar{u},\bar{v})-g^p_v(\bar{u},\bar{v})g^q_u(\bar{u},\bar{v}),\\
    \sigma &\coloneqq s^{p\rightarrow q}(\bar{v})\left(g^p_v(\bar{u},\bar{v})c_u^{p \rightarrow q}(\bar{u})-s^{p\rightarrow p}(\bar{u})c_u^{p \rightarrow p}(\bar{u})\gamma^{p \rightarrow q}(\bar{u},\bar{v})\right).
\end{align}
Since $(\bar{u},\bar{v})$ is temporally stable, (\ref{condition: temporal stability determinant updated}) implies that $\xi + \sigma > 0$. Furthermore, we have
\begin{align}
    \left|\hat{\phi}(k)\right| = \left|\int \phi(x) e^{ikx} \,dx\right| \leq \int \left|\phi(x)\right| \left|e^{ikx}\right| dx = \int \phi(x) \,dx = 1.
\end{align}
Hence, if $\sigma \leq 0$, we find
\begin{align}
    \xi + \sigma \hat{\phi}(k) \geq \xi + \sigma \sup_k\hat{\phi}(k) = \xi + \sigma > 0,
\end{align}
for every $k$. So, the zero-diffusion determinant (\ref{determinant appendix II}) is strictly positive and, therefore, $(\bar{u},\bar{v})$ is not Turing unstable. Thus, $\sigma > 0$ is a necessary condition for $(\bar{u},\bar{v})$ to be Turing unstable. Since $s^{p \rightarrow q}(\bar{v}) \geq 0$ by its definition as a susceptibility function, we have $\sigma > 0$ exactly when (\ref{condition II}) holds.

Next, we consider $\xi \geq 0$. Since $\sigma > 0 $ and $\inf_k \hat{\phi}(k) = 0$, we have 
\begin{align}
    \xi + \sigma \hat{\phi}(k) \geq 0,
\end{align}
for every $k$. Hence, the zero-diffusion determinant (\ref{determinant appendix II}) is non-negative, and, consequently, $(\bar{u},\bar{v})$ is not Turing unstable. So, $\xi < 0$ is also a necessary condition for $(\bar{u},\bar{v})$ to be Turing unstable.

Finally, we take $\sigma>0$ and $\xi<0$. Since $\inf_k \hat{\phi}(k) = 0$, there exists some wavenumber $\tilde{k}$ such that
\begin{align}
    \hat{\phi}(\tilde{k}) < - \frac{\xi}{2\sigma}.
\end{align}
Consequently,
\begin{align}
    &\text{Det}\left(\mathcal{A}_{D^p=D^q=0}(\tilde{k};(\bar{u},\bar{v})\right) = \xi + \sigma \hat{\phi}(\tilde{k}) < \xi - \frac{\xi \sigma}{2\sigma} = \frac{\xi}{2} < 0,
\end{align}
implying that the zero-diffusion determinant is negative for $k$ near $\tilde{k}$. In turn, the full determinant (\ref{determinant appendix}) is also negative near $\tilde{k}$, provided that $D^p$ and $D^q$ are sufficiently small. Hence, $(\bar{u},\bar{v})$ is Turing unstable.
\end{proof}

\subsection{The proof of Corollary \ref{corollary: Turing overlapping root zones}}

\begingroup
\renewcommand{\thecorollary}{6.3}
\begin{corollary}
Under the assumptions of Proposition \ref{proposition: Turing overlapping root zones}, the conditions
\begin{align}
\tag{6.11}
    g^p_v(\bar{u},\bar{v}) < 0,\\
\tag{6.12}    
    g^q_u(\bar{u},\bar{v}) < 0,
\end{align}
are necessary for $(\bar{u},\bar{v})$ to be Turing unstable.
\end{corollary}
\endgroup

\begin{proof}
By Proposition \ref{proposition: Turing overlapping root zones}, we require
\begin{align}
    \xi \coloneqq s^{p \rightarrow p}(\bar{u}) s^{p \rightarrow q}(\bar{v})\gamma^{p \rightarrow p}(\bar{u},\bar{v})\gamma^{p\rightarrow q}(\bar{u},\bar{v})-g^p_v(\bar{u},\bar{v})g^q_u(\bar{u},\bar{v}) < 0,
\end{align}
for $(\bar{u},\bar{v})$ to be Turing unstable. By assumption, $\gamma^{p \rightarrow p}(\bar{u},\bar{v}) \leq 0$, while $\gamma^{p \rightarrow q}(\bar{u},\bar{v}) < 0$ by temporal stability (see (\ref{condition: temporal stability trace 1 sharing resources})). Moreover, by their definition as susceptibility functions, we have $s^{p \rightarrow p}(\bar{u}),s^{p \rightarrow q}(\bar{v}) \geq 0$. Hence, the first term of $\xi$ is non-negative, and $\xi < 0$ therefore requires
\begin{align}
    g^p_v(\bar{u},\bar{v})g^q_u(\bar{u},\bar{v}) > 0 . 
\end{align}
Since both $g^p_v(\bar{u},\bar{v})$ and $g^q_u(\bar{u},\bar{v})$ are non-positive by (\ref{condition: only competition}), they must be strictly negative.

\end{proof}

\subsection{The proof of Proposition \ref{proposition: no Turing Hopf interspecific competition}}

\begingroup
\renewcommand{\theproposition}{7.1}
\begin{proposition}
\label{proposition: no Turing Hopf interspecific competition appendix}
    A positive homogeneous equilibrium $(\bar{u},\bar{v})$ of model (\ref{model: cross competition only}) that is temporally stable cannot undergo a Turing-Hopf bifurcation.
\end{proposition}
\endgroup

\begin{proof}
Let $(\bar{u},\bar{v})$ be a positive homogeneous equilibrium of model (\ref{model: cross competition only}) that is temporally stable. The stability matrix evaluated at this equilibrium reads,
\begin{align}
\label{stability matrix interspecific only appendix}
\begin{split}
   &\mathcal{A}(k;(\bar{u},\bar{v})\\ &\quad\quad= \begin{pmatrix} g^p_u(\bar{u},\bar{v}) -s^{q \rightarrow p}_u(\bar{u})c^{q \rightarrow p}(\bar{v}) - D^pk^2 & g^p_v(\bar{u},\bar{v})-s^{q \rightarrow p}(\bar{u})c_v^{q \rightarrow p}(\bar{v})\hat{\phi}^{q \rightarrow p}(k) \\ g^q_u(\bar{u},\bar{v})-s^{p \rightarrow q}(\bar{v})c_u^{p \rightarrow q}(\bar{u})\hat{\phi}^{p \rightarrow q}(k) & g^q_v(\bar{u},\bar{v})-s_v^{p \rightarrow q}(\bar{v})c^{p \rightarrow q}(\bar{u}) - D^q k^2 \end{pmatrix}.
\end{split}
\end{align}
The trace of this matrix equals,
\begin{align}
    \operatorname{Tr}\left(\mathcal{A}(k;(\bar{u},\bar{v}))\right) = \operatorname{Tr}\left(\mathcal{A}(0;(\bar{u},\bar{v}))\right)-\left(D^p+D^q\right)k^2<0,
\end{align}
where the inequality follows from the requirement (\ref{condition: temporal stability trace}) for temporal stability. Hence, the trace of the stability matrix is always negative for all wavenumbers $k$, and we can therefore exclude the occurrence of a Turing-Hopf bifurcation.

\end{proof}

\subsection{The proof of Proposition \ref{proposition: no Turing interspecific competition}}

\begingroup
\renewcommand{\theproposition}{7.2}
\begin{proposition}
\label{proposition: no Turing interspecific competition appendix}
    A positive homogeneous equilibrium $(\bar{u},\bar{v})$ of model (\ref{model: cross competition only}) that is temporally stable cannot undergo a Turing bifurcation.
\end{proposition}
\endgroup

\begin{proof}
Let $(\bar{u},\bar{v})$ be a positive homogeneous equilibrium of (\ref{model: cross competition only}) that is temporally stable. The stability matrix $\mathcal{A}(k;(\bar{u},\bar{v}))$ evaluated at this equilibrium is given in (\ref{stability matrix interspecific only appendix}). Its determinant can be written as follows,
\begin{align}
\begin{split}
\label{inter only: determinant}
    &\operatorname{Det}\left(\mathcal{A}(k;(\bar{u},\bar{v}))\right) = D^pD^qk^4-\left(D^p\mathcal{A}_{22}(0;(\bar{u},\bar{v}))+D^q\mathcal{A}_{11}(0;(\bar{u},\bar{v}))\right)k^2\\&+\operatorname{Det}\left(\mathcal{A}(0;(\bar{u},\bar{v}))\right)+s^{q \rightarrow p}(\bar{u})c_v^{q \rightarrow p}(\bar{v})s^{p \rightarrow q}(\bar{v})c_u^{p \rightarrow q}(\bar{u})\left(1-\hat{\phi}^{q \rightarrow p}(k)\hat{\phi}^{p \rightarrow q}(k)\right)\\
    &+g^p_v(\bar{u},\bar{v})s^{p \rightarrow q}(\bar{v})c_u^{p \rightarrow q}(\bar{u})\left(\hat{\phi}^{p \rightarrow q}(k)-1\right)+g^q_u(\bar{u},\bar{v})s^{q \rightarrow p}(\bar{u})c_v^{q \rightarrow p}(\bar{v})\left(\hat{\phi}^{q \rightarrow p}(k)-1\right).
\end{split}
\end{align}
Since $D^p,D^q>0$, the first term is non-negative for all wavenumbers $k$. The same holds for the second term by (\ref{condition: temporal stability trace updated I})-(\ref{condition: temporal stability trace updated II}) (necessary conditions for temporal stability). Temporal stability (see (\ref{condition: temporal stability determinant updated})) also ensures that the third term is strictly positive.

Furthermore, since $g^p_v(\bar{u},\bar{v}),g^q_u(\bar{u},\bar{v})\leq 0$ by (\ref{condition: only competition}), since $s^{q \rightarrow p}(\bar{u}),s^{p \rightarrow q}(\bar{v}) \geq 0$ by their definition as susceptibility functions, since $c^{p \rightarrow q}_u(\bar{u}),c^{q \rightarrow p}_v(\bar{v}) \geq 0$ by (\ref{condition: comp press increasing}) and since $|\hat{\phi}^{p \rightarrow q}(k)|,
|\hat{\phi}^{q \rightarrow p}(k)|\leq 1$, as shown in the proof of Proposition \ref{proposition: Turing overlapping root zones}, the remaining three terms are non-negative as well, for all wavenumbers $k$.

Consequently, the determinant of the stability matrix is positive for all wavenumbers $k$, and thus, the model (\ref{model: cross competition only}) does not allow for Turing bifurcations.

\section{Numerical Method}
\label{appendix: numerical method}

The figures presented in this manuscript were produced using MATLAB. We used the method of lines to discretize the spatial domain $[0,L]$, where $L \in \mathbb{R}_{>0}$. Time integration of the resulting system of ODEs was performed using MATLAB's built-in ode15s solver. For simulations of each model configuration, the initial condition consisted of the corresponding positive homogeneous equilibrium $(\bar{u},\bar{v})$, to which a small spatially heterogeneous perturbation was added.

The non-local integral terms were evaluated numerically using the following finite-sum approximation at each grid point $x=x_i$:
\begin{align}
    \int \phi(x'-x_i)\, c(u(x',t))\,dx' \approx \Delta x\sum^{N}_{j=1}\phi(x_j-x_i)c(u(x_j,t)).
\end{align}

We considered periodic boundary conditions in all simulations. For model configurations involving kernels with infinite support, the kernels were restricted to the interval $[-\frac{L}{2},\frac{L}{2}]$, preventing their tails from overlapping under periodic extension. This avoids multiple contributions from periodic copies of the same non-local interaction. Moreover, we chose the computational domain sufficiently large to ensure that the kernel mass contained within it is close to the total kernel mass. Specifically, we required,
\begin{align}
    \int_{-L/2}^{L/2} \phi(x') dx' > 1- \varepsilon,
\end{align}
where $\varepsilon \in \mathbb{R}_{>0}$ is small. Throughout our simulations, we set $\varepsilon = 0.0001$.
    
\end{proof}

\end{appendices}

\subsubsection*{Acknowledgments}
This research was supported by the Dutch Research Council (NWO) through the project ``Resilience in Complex Systems through Adaptive Spatial Pattern Formation'' (project number OCENW.M20.169), with contributions from J.V. and A.D. Additional funding for A.D. was provided by the European Research Council through the ERC-Synergy project RESILIENCE (proposal number 101071417).

\bibliographystyle{unsrtnat} 
\bibliography{ref}

@article{Vignal2025,
author = {Vignal, T. and Baudena, M. and Sherratt, J. and Mayor, A.G.},
title = {Surviving the winds through pattern formation: mathematical modelling of heather stripes in {Scotland}},
journal = {Journal of Ecology},
volume = {113},
number = {12},
pages = {3510--3521},
year = {2025},
}

@article{Schenk2002,
author = {Schenk, H.J. and Jackson, R.B.},
title = {Rooting depths, lateral root spreads and below-ground/above-ground allometries of plants in water-limited ecosystems},
journal = {Journal of Ecology},
volume = {90},
number = {3},
pages = {480--494},
year = {2002},
}

@article{Tanzy2015,
author = {Tanzy, M.C. and Volpert, V.A. and Bayliss, A. and Nehrkorn, M.E.},
title = {A {Nagumo-type} model for competing populations with nonlocal coupling},
journal = {Mathematical Biosciences},
volume = {263},
pages = {70--82},
year = {2015},
}

@article{Britton1989,
author = {Britton, N.F.},
title = {Aggregation and the competitive exclusion principle},
journal = {Journal of Theoretical Biology},
volume = {136},
number = {1},
pages = {57--66},
year = {1989},
}

@article{Andreguetto2021,
author = {Andreguetto Maciel, G. and Martinez-Garcia, R.},
title = {Enhanced species coexistence in {Lotka-Volterra} competition models due to nonlocal interactions},
journal = {Journal of Theoretical Biology},
volume = {530},
pages = {110872},
year = {2021},
}

@article{Ni2018,
author = {Ni, W. and Shi, J. and Wang, M.},
title = {Global stability and pattern formation in a nonlocal diffusive {Lotka-Volterra} competition model},
journal = {Journal of Differential Equations},
volume = {264},
number = {11},
pages = {6891--6932},
year = {2018},
}

@article{Simoy2023,
author = {Simoy, M.I. and Kuperman, M.N.},
title = {Non-local interaction effects in models of interacting populations},
journal = {Chaos, Solitons \& Fractals},
volume = {167},
pages = {112993},
year = {2023},
}

@article{Bayliss2015,
author = {Bayliss, A. and Volpert, V.A.},
title = {Patterns for competing populations with species specific nonlocal coupling},
journal = {Mathematical Modelling of Natural Phenomena},
volume = {10},
number = {6},
pages = {30--47},
year = {2015},
}

@article{Tanzy2013,
author = {Tanzy, M.C. and Volpert, V.A. and Bayliss, A. and Nehrkorn, M.E.},
title = {Stability and pattern formation for competing populations with asymmetric nonlocal coupling},
journal = {Mathematical Biosciences},
volume = {246},
number = {1},
pages = {14--26},
year = {2013},
}

@article{Segal2013,
author = {Segal, B.L. and Volpert, V.A. and Bayliss, A.},
title = {Pattern formation in a model of competing populations with nonlocal interactions},
journal = {Physica D: Nonlinear Phenomena},
volume = {253},
pages = {12--22},
year = {2013},
}

@article{Krause2024,
author = {Krause, A.L. and Gaffney, E.A. and Jewell, T.J. and Klika, V. and Walker, B.J.},
title = {Turing instabilities are not enough to ensure pattern formation},
journal = {Bulletin of Mathematical Biology},
volume = {86},
number = {2},
pages = {21},
year = {2024},
}

@article{vanderVoort2025,
author = {van der Voort, J. and Baudena, M. and Meron, E. and Rietkerk, M. and Doelman, A.},
title = {Vegetation patterning can both impede and trigger critical transitions from savanna to grassland},
journal = {Environmental Research Letters},
volume = {20},
number = {9},
pages = {094052},
year = {2025},
}

@article{vanderVoort2026,
author = {van der Voort, J. and Martinez-Garcia, R. and Doelman, A.},
title = {Vegetation pattern formation induced by local growth outpacing susceptibility to non-local competition},
journal = {Journal of Theoretical Biology},
volume = {626},
pages = {112441},
year = {2026},
}

@article{Cosner1984,
author = {Cosner, C. and Lazer, A.C.},
title = {Stable coexistence states in the {Volterra-Lotka} competition model with diffusion},
journal = {SIAM Journal on Applied Mathematics},
volume = {44},
number = {6},
pages = {1112--1132},
year = {1984},
}

@article{TumberDavila2022,
author = {Tumber-Dávila, S.J. and Schenk, H.J. and Du, E. and Jackson, R.B.},
title = {Plant sizes and shapes above and belowground and their interactions with climate},
journal = {New Phytologist},
volume = {235},
number = {3},
pages = {1032--1056},
year = {2022},
}

@article{Holdo2023,
author = {Holdo, R.M. and Nippert, J.B.},
title = {Linking resource‐ and disturbance‐based models to explain tree-grass coexistence in savannas},
journal = {New Phytologist},
volume = {237},
number = {6},
pages = {1966--1979},
year = {2023},
}

@article{Case2020,
author = {Case, M.F. and Nippert, J.B. and Holdo, R.M. and Staver, A.C.},
title = {Root-niche separation between savanna trees and grasses is greater on sandier soils},
journal = {Journal of Ecology},
volume = {108},
number = {6},
pages = {2298--2308},
year = {2020},
}

@article{Ward2013,
author = {Ward, D. and Wiegand, K. and Getzin, S.},
title = {Walter's two-layer hypothesis revisited: back to the roots!},
journal = {Oecologia},
volume = {172},
number = {3},
pages = {617--630},
year = {2013},
}

@article{Walter1939,
author     = {Walter, H.},
title      = {Grasland, {Savanne} und {Busch} der arideren {Teile} {Afrikas} in ihrer ökologischen {Bedingtheit}},
journal   = {Jahrbücher für wissenschaftliche Botanik},
volume    = {87},
number    = {5},
pages     = {750--860},
year      = {1939},
}

@article{Staver2019,
author = {Staver, A.C. and Asner, G.P. and Rodriguez-Iturbe, I. and Levin, S.A. and Smit, I.P.J.},
title = {Spatial patterning among savanna trees in high-resolution, spatially extensive data},
journal = {Proceedings of the National Academy of Sciences},
volume = {116},
number = {22},
pages = {10681--10685},
year = {2019},
}

@article{Clerc2005,
author = {Clerc, M.G. and Escaff, D. and Kenkre, V.M.},
title = {Patterns and localized structures in population dynamics},
journal = {Physical Review E},
volume = {72},
number = {5},
pages = {056217},
year = {2005},
}

@article{Fuentes2003,
author = {Fuentes, M.A. and Kuperman, M.N. and Kenkre, V.M.},
title = {Nonlocal interaction effects on pattern formation in population dynamics},
journal = {Physical Review Letters},
volume = {91},
number = {15},
pages = {158104},
year = {2003},
}

@article{MartinezGarcia2013a,
author = {Martinez-Garcia, R. and Calabrese, J.M. and López, C.},
title = {Spatial patterns in mesic savannas: the local facilitation limit and the role of demographic stochasticity},
journal = {Journal of Theoretical Biology},
volume = {333},
pages = {156--165},
year = {2013},
}

@article{MartinezGarcia2013b,
author = {Martinez‐Garcia, R. and Calabrese, J.M. and Hernández‐García, E. and López, C.},
title = {Vegetation pattern formation in semiarid systems without facilitative mechanisms},
journal = {Geophysical Research Letters},
volume = {40},
number = {23},
pages = {6143--6147},
year = {2013},
}

@article{Pigolotti2010,
author = {Pigolotti, S. and López, C. and Hernández-García, E. and Andersen, K.H.},
journal = {Theoretical Ecology},
title = {How {Gaussian} competition leads to lumpy or uniform species distributions},
volume = {3},
number = {2},
pages = {89--96},
year = {2010},
}

@article{Pigolotti2007,
author = {Pigolotti, S. and López, C. and Hernández-García, E.},
title = {Species clustering in competitive {Lotka-Volterra} models},
journal = {Physical Review Letters},
volume = {98},
number = {25},
pages = {258101},
year = {2007},
}

@article{Siero2015,
author = {Siero, E. and Doelman, A. and Eppinga, M.B. and Rademacher, J.D.M. and Rietkerk, M. and Siteur, K.},
title = {Striped pattern selection by advective reaction-diffusion systems: resilience of banded vegetation on slopes},
journal = {Chaos},
volume = {25},
number = {3},
pages = {036411},
year = {2015},
}

@article{Bastiaansen2019,
author = {Bastiaansen, R. and Carter, P. and Doelman, A.},
title = {Stable planar vegetation stripe patterns on sloped terrain in dryland ecosystems},
journal = {Nonlinearity},
volume = {32},
number = {8},
pages = {2759-2814},
year = {2019},
}

@article{Villar-Sepúlveda2023,
author = {Villar-Sepúlveda, E. and Champneys, A.R.},
title = {General conditions for {Turing} and wave instabilities in reaction-diffusion systems},
journal = {Journal of Mathematical Biology},
volume = {86},
number = {3},
pages = {39},
year = {2023},
}

@article{Scholes1997,
author = {Scholes, R.J. and Archer, S.R.},
title = {Tree-grass interactions in savannas},
journal = {Annual Review of Ecology, Evolution, and Systematics},
volume = {28},
pages = {517--544},
year = {1997},
}

@article{Dohn2017,
author = {Dohn, J. and Augustine, D.J. and Hanan, N.P. and Ratnam, J. and Sankaran, M.},
title = {Spatial vegetation patterns and neighborhood competition among woody plants in an {East African} savanna},
journal = {Ecology},
volume = {98},
number = {2},
pages = {478--488},
year = {2017},
}

@article{Granato2019,
author = {Granato, E.T. and Meiller-Legrand, T.A. and Foster, K.R.},
title = {The evolution and ecology of bacterial warfare},
journal = {Current Biology},
volume = {29},
number = {11},
pages = {R521--R537},
year = {2019},
}

@article{Paulau2014,
author = {Paulau, P.V. and Gomila, D. and López, C. and Hernández-García, E.},
title = {Self-localized states in species competition},
journal = {Physical Review E},
volume = {89},
number = {3},
pages = {032724},
year = {2014},
}

@article{vanderStelt2013,
author = {van der Stelt, S. and Doelman, A. and Hek, G. and Rademacher, J.D.M.},
title = {Rise and fall of periodic patterns for a generalized {Klausmeier-Gray-Scott} model},
journal = {Journal of Nonlinear Science},
volume = {23},
number = {1},
pages = {39--95},
year = {2013},
}

@book{Walter1971,
author = {Walter, H.},
title = {Ecology of tropical and subtropical vegetation},
year = {1971},
publisher = {Oliver \& Boyd},
}

@incollection{Doelman2019,
    author    = {Doelman, A.},
    title     = {Pattern formation in reaction-diffusion systems -- an explicit approach},
    booktitle = {Complexity Science: An Introduction},
    pages     = {129--182},
    publisher = {World Scientific},
    year      = {2019},
}

@article{Korvasová2015,
title = {Investigating the {Turing} conditions for diffusion-driven instability in the presence of a binding immobile substrate},
author = {Korvasová, K. and Gaffney, E.A. and Maini, P.K. and Ferreira, M.A. and Klika, V.},
journal = {Journal of Theoretical Biology},
volume = {367},
pages = {286--295},
year = {2015},
}

@article{Kumar2011,
author = {Kumar, N. and Horsthemke, W.},
title = {Effects of cross diffusion on {Turing} bifurcations in two-species reaction-transport systems},
journal = {Physical Review E},
volume = {83},
number = {3},
pages = {036105},
year = {2011},
}

@article{Champneys2021,
author = {Champneys, A.R. and Al Saadi, F. and Breña–Medina, V.F. and Grieneisen, V.A. and Marée, A.F.M. and Verschueren, N. and Wuyts, B.},
title = {Bistability, wave pinning and localisation in natural reaction-diffusion systems},
journal = {Physica D: Nonlinear Phenomena},
pages = {132735},
volume = {416},
year = {2021},
}

@article{Liu2013,
author = {Liu, Q. and Doelman, A. and Rottschäfer, V. and de Jager, M. and Herman, P.M.J. and Rietkerk, M. and van de Koppel, J.},
title = {Phase separation explains a new class of self-organized spatial patterns in ecological systems},
journal = {Proceedings of the National Academy of Sciences},
volume = {110},
number = {29},
pages = {11905--11910},
year = {2013},
}

@article{Aranson2002,
author = {Aranson, I.S. and Kramer, L.},
title = {The world of the complex {Ginzburg-Landau} equation},
journal = {Reviews of Modern Physics},
volume = {74},
number = {1},
pages = {99--143},
year = {2002},
}

@article{Cross1993,
author = {Cross, M.C. and Hohenberg, P.C.},
title = {Pattern formation outside of equilibrium},
journal = {Reviews of Modern Physics},
volume = {65},
number = {3},
pages = {851--1112},
year = {1993},
}

\end{document}